\documentclass[11pt,a4paper]{article}

\usepackage[margin=2.5cm]{geometry}
\usepackage{lmodern}
\usepackage{amsmath,amssymb,amsthm}
\usepackage{graphicx,xcolor}
\usepackage{algorithm,algorithmic}
\usepackage{enumerate,caption}
\usepackage{hyperref}

\definecolor{darkgreen}{rgb}{0,0.5,0}
\hypersetup{
    colorlinks=true,
    linkcolor=darkgreen,
    citecolor=blue,
    urlcolor=blue
}

\newtheorem{theorem}{Theorem}[section]
\newtheorem{claim}[theorem]{Claim}
\newtheorem{lemma}[theorem]{Lemma}
\newtheorem{corollary}[theorem]{Corollary}

\newcommand{\naturals}{\mathbb{N}}
\newcommand{\integers}{\mathbb{Z}}
\newcommand{\reals}{\mathbb{R}}
\newcommand{\bone}{\mathbf{1}}
\newcommand{\bzero}{\mathbf{0}}
\DeclareMathOperator*{\Ex}{\mathbb{E}}
\newcommand{\nlp}[2]{\mathrm{NLP}_{#1,#2}}
\newcommand{\sdp}[2]{\mathrm{SDP}_{#1,#2}}

\def\lbOLD{4.1520}
\def\ubOLD{4.2574}
\def\ublbOLDgap{0.1054}

\def\ub{4.25066845}
\def\ubcert{4.25066844159893079283}
\def\ubexact{4.25066844159893079282447285593895\ldots}
\def\ubsupportsize{570{,}645{,}792{,}473{,}378{,}076}
\def\ubmovementlower{16}
\def\ubmovementupper{115}

\def\ubsimple{4.25066844999969857365}
\def\ubsupportsizesimple{170{,}468{,}081}
\def\ubmovementlowersimple{16}
\def\ubmovementuppersimple{62}

\def\lbexact{4.25017422029344793532\ldots}
\def\lbfrac{\frac{38282166069546521}{9007199254740992}}
\def\lbT{43}
\def\lbK{2}
\def\lbcols{66{,}511{,}215{,}804}
\def\lbD{32{,}768{,}000{,}000{,}000{,}000}
\def\lbprefixes{18{,}220}
\def\lbTnew{82}
\def\lbKnew{3}
\def\lbsignedfrac{\frac{74774976320967}{17592186044416}}
\def\lbsignedexact{4.25046529931972827398\ldots}

\def\lbnew{4.25054104}
\def\lbnewfrac{\frac{37388154463357}{8796093022208}}
\def\lbnewexact{4.25054104918638131493\ldots}

\def\ublbNEWgap{0.00012739241254947789\ldots}
\def\ublbNEWgaprounded{0.00012741}
\def\ubconjecturegap{0.00066844159893079282\ldots}

\begin{document}

\title{
New Methods for Symmetric Rendezvous on the Line: \\
Improved Bounds and a Structural Result
\thanks{Computations were performed on the Nibi supercomputer at the University of Waterloo (SHARCNET). Nibi is funded by Innovation, Science and Economic Development Canada through the Digital Research Alliance of Canada, and by Ontario's Ministry of Colleges, Universities, Research Excellence and Security through Compute Ontario.}
}

\author{
  Konstantinos Georgiou\thanks{
ORCID: \url{https://orcid.org/0009-0007-9677-341X}. Research supported in part by an NSERC Discovery Grant and by the Toronto Metropolitan University Faculty of Science Dean's Research Fund.
}\\[1ex]
  \small Department of Mathematics, Toronto Metropolitan University, Toronto, Ontario, Canada\\
  \small \texttt{konstantinos@torontomu.ca}
}

\maketitle

\begin{abstract}
In the \emph{Symmetric Rendezvous Problem on the Line}, two mobile agents are placed at known distance $2$ on an infinite line, without knowing the direction of one another. The agents execute the same randomized algorithm, with the objective of minimizing their expected meeting time. The problem was formally introduced by Alpern in 1995, and despite a long series of improvements, a closed-form expression for the optimal symmetric rendezvous value (optimal expected meeting time) $\mathcal R$ remains unknown. 
The previously best published bounds, established by Han et al. in 2008, were $\lbOLD \leq\mathcal R\leq \ubOLD$, leaving an additive gap of $\ublbOLDgap$. In this work, we improve both bounds, proving that
$
\lbnew<\mathcal R<\ub,
$
reducing the additive gap between our bounds to less than $\ublbNEWgaprounded$.
In recent concurrent work, Alpern et al. also obtained improved bounds.
Their subsequently reported lower bound is stronger than ours, while our upper bound is stronger than theirs. 

Our first two main technical contributions pertain to new approaches for obtaining both upper and lower bounds. For the upper bound, we retain the periodic resampling approach used in several previous upper-bound constructions, but introduce a more restrictive class of distance-preserving movement families, which we call \emph{hitting families}. 
Their additional structure simplifies the search for larger families of movements, including movements of different lengths, and allows us to improve the previous upper bound. For the lower bound, we introduce a new relaxation of the rendezvous problem, in which the agents are given additional information after executing a prescribed number of movements. The resulting optimization problem admits a semidefinite relaxation, from which we derive our improved lower bound. Both bounds, and their ingredients, are obtained using computer-assisted calculations with exact (rational) certificates that can be verified rigorously. 
%Their correctness is established by exact (rational) certificates, including a rigorous verification of positive semidefiniteness for the lower-bound certificate.

Our third main technical contribution concerns a conjecture of Han et al. from 2008, namely that the optimal rendezvous value can be approached arbitrarily closely by algorithms that repeatedly sample finite movements, and that this value equals $4.25$.
We establish the first part of their conjecture in a stronger form, proving that the optimal rendezvous value can be approached arbitrarily closely by sampling \emph{uniformly} and repeatedly from finite hitting families of distinct movements of equal length.
Moreover, our construction shows that our improved upper bound can also be approached arbitrarily closely using uniform distributions over such families.
The conjecture that $\mathcal R=4.25$ is refuted both by our lower bound and by the concurrent work of Alpern et al.
\\ ~~\\
\vspace{0.5cm}
\end{abstract}

\newpage
\tableofcontents
\newpage

%=====================================================
%=====================================================
%=====================================================
%=====================================================
\section{Introduction}
%=====================================================
%=====================================================
%=====================================================
%=====================================================

In a rendezvous game, two or more mobile agents are placed at unknown locations in a search domain, and their objective is to meet as quickly as possible. Rendezvous problems can be seen as a special type of search games, in which the agents being searched for are also trying to be found. This differs from traditional search games, where a hidden target may be placed adversarially and does not participate in the search. Nevertheless, even though the agents in a rendezvous problem have a common objective, they may lack the information or the attributes necessary to coordinate their movements. Such limitations may pertain to their relative locations, a common orientation of the search domain, or their ability to communicate. Rendezvous problems have been studied for several decades, with numerous variations on both discrete and continuous domains.

In this work we revisit the \emph{Symmetric Rendezvous Problem on the Line}, introduced by Alpern in 1995~\cite{Alpern1995RendezvousSearch}. 
In this problem, two unit-speed agents are placed at known distance on an infinite line, but without knowing the direction of one another, and without sharing a common notion of orientation. Moreover, the agents are indistinguishable, in the sense that they are required to execute the same (symmetric) randomized algorithm, using independent randomness. The objective is to minimize their expected meeting time. Despite a long series of improvements to both upper and lower bounds, finding a closed-form expression for the optimal rendezvous value $\mathcal R$ remains a central open problem in the field. 

Our work introduces new approaches for obtaining both upper and lower bounds on $\mathcal R$. For the upper bounds, we revisit the repeated-sampling approach of previous works, in which an algorithm is specified by a finite collection of movements and a probability distribution over them. The agents independently sample movements according to this distribution, and they resample whenever rendezvous does not occur. We refine this approach by introducing a more restricted class of algorithms, which we call \emph{hitting algorithms}, based on movement collections that we call \emph{hitting families}. These are families in which any two distinct movements guarantee rendezvous, and whose movements are not required to have the same length.
For the lower bounds, we introduce a new revelation mechanism, which gives the agents additional information by revealing their locations after a prescribed number of movements. This leads to a relaxation of the original problem, which we further relax (similar to previous approaches) using semidefinite programming.

Finally, we complement these results with a structural theorem that we consider to be of independent interest. Previous upper bound approaches required identifying both a suitable collection of movements and a probability distribution over them. We prove that the optimal rendezvous value can be approached arbitrarily closely by hitting algorithms using finite families of \emph{distinct movements} of equal length, sampled \emph{uniformly}. Thus, the search for optimal rendezvous algorithms can be restricted to the choice of the movements alone, without having to optimize their probability distribution.
Moreover, applying this construction to the hitting family used for our new upper bound shows that the same bound can be approached arbitrarily closely using uniform probabilities.

%------------------------------------------------------------------------------------------
\subsection{Related Work}
%------------------------------------------------------------------------------------------
Early studies in search theory date back to the work of Koopman on the relative motion of a searcher and a target~\cite{Koopman1956KinematicBases}. Rendezvous problems were proposed informally by Alpern in 1976, motivated, among others, by the astronaut problem, in which two agents search for one another on a sphere without a common orientation, and the telephone problem, in which players try to communicate using telephones with unknown pairings~\cite{Alpern2013TenOpenProblems,AlpernGal2003SearchGamesRendezvous}. Since then, rendezvous and related search problems have received extensive attention; see the books and surveys~\cite{Alpern2002PersonalPerspective,AlpernEtAl2013SearchTheory,Gasieniec2013RendezvousProblem,Pelc2012NetworkSurvey,Pelc2019DeterministicRendezvous}.

Rendezvous problems have been studied extensively on different domains, including discrete locations~\cite{AndersonWeber1990DiscreteLocations,CembranoFischerKlimm2026Locations,Weber2012ThreeLocations}, rings and cycles~\cite{KranakisKrizancMarkou2010Ring}, general networks~\cite{DessmarkEtAl2006Graphs,TaShmaZwick2014Exploration,YuYung1996DynamicSymmetry}, trees~\cite{BhagatPelc2024InfiniteTrees}, and the plane~\cite{DieudonnePelcPetit2023Plane}. Variations of these problems arise from the agents' specifications, such as whether their algorithms are deterministic or randomized, their movements are synchronous or asynchronous~\cite{DeMarcoEtAl2006Asynchronous}, they have distinct labels or are anonymous, or they share a common orientation. Other studies concern restrictions on memory~\cite{DasPelc2026Automata,FraigniaudPelc2013MemoryGap}, advice~\cite{MillerPelc2015Advice}, or information available through markers~\cite{LeoneAlpern2018Markers}. Symmetric rendezvous with advice has also been considered with a common geometric reference point~\cite{GeorgiouGriffithsYakubov2019Advice}. A closely related problem is gathering, where more than two agents are required to meet, including oblivious robots with visibility in the plane and on rings~\cite{FlocchiniEtAl2005Visibility,KlasingMarkouPelc2008Gathering}.

For rendezvous on the line, variations include distinguishable agents using different strategies~\cite{AlpernBeck1999DoubleSearch,AlpernGal1995Distinguishable}, labeled locations~\cite{BourreauNarayananNolin2026LabeledLines,ChesterTutuncu2004LabeledLine}, and unknown initial distance~\cite{KlimmSagnolSkutellaTran2022Competitive,OzsoyellerBeveridgeIsler2013UnknownDistance}. 
In the last setting, Klimm et al.~\cite{KlimmSagnolSkutellaTran2022Competitive} obtained an upper bound of $13.93$ on the competitive ratio, using randomized strategies in which the agents' movements depend on their previous choices, while the best lower bounds known to the problem are derived directly from the known distance setting. 
%As observed by Klimm et al.~\cite{KlimmSagnolSkutellaTran2022Competitive}, lower bounds for the known-distance problem also %apply to the competitive ratio when the initial distance is unknown. Consequently, our improved lower bound %$\lbfrac$ also applies to this setting.
More recently, oblivious rendezvous on the integer line was studied in~\cite{GeorgiouGravelKapusinMandic2026Oblivious}, where an agent's next move depends only on her distance from her own starting point, and not on her movement history. For initial distance $2d$, the optimal expected time in this restricted model is $\Theta(d^2)$ when $d$ is known, while for unknown distance the expected time is $O(d^{2+\eta})$ for every fixed $\eta>0$. In contrast, the present work allows the agents to use their entire movement history.

We next consider the symmetric rendezvous problem on the line with known initial distance. Table~\ref{tab:historical-rendezvous-bounds} summarizes the evolution of its upper and lower bounds. Early upper bounds used repeated movement patterns~\cite{Alpern1995RendezvousSearch,AndersonEssegaier1995Indistinguishable,Baston1999TwoProblems}. Uthaisombut~\cite{Uthaisombut2006Rendezvous} also considered patterns of different lengths and derived a lower bound from a finite search horizon. Alpern~\cite{Alpern2007RevealedInformation} introduced revealed-information lower bounds, while Han et al.~\cite{HanDuVeraZuluaga2008} used fractional quadratic programming and semidefinite relaxations, and proved that integer-time turning strategies suffice. 
Later work used Bayesian reasoning to construct and reinterpret rendezvous strategies, without improving the best upper bound~\cite{BraunWierman2019Bayesian}. 
A further numerical lower bound of approximately $4.1996$ was reported in a Master's thesis~\cite{vanBerkum2015LowerBounds}.
%We therefore list it separately from the established bounds. 

The numerical results of Han et al.~\cite{HanDuVeraZuluaga2008}
led them to conjecture that their $n$-Markovian strategies suffice
to approach the optimal rendezvous value, and that $\mathcal R=4.25$.
The first part of this conjecture is implicit in the
construction of Braun and Wierman~\cite{BraunWierman2019Bayesian},
although they did not explicitly establish this connection.
The additional and complementary contribution of the current work is to prove the stronger result that the optimal
rendezvous value can be approached using uniform distributions
over hitting families of distinct movements of equal length.
In recent concurrent work, Alpern et al.~\cite{AlpernDuHanLeone2026Rendezvous} obtained significantly improved bounds on the symmetric rendezvous value, establishing in the third version of their preprint that
$$
4.250419600003733045<\mathcal R<4.250674441443631378.
$$
In particular, their lower bound refutes the conjecture of Han et al.~\cite{HanDuVeraZuluaga2008} that $\mathcal R=4.25$.
In the fourth version of their preprint, they established the stronger bounds previously reported in their repository\footnote{\url{https://github.com/Duke1968/rendezvous-line-verification/releases/tag/v4.0.0}}
$$
4.250666578000050321<\mathcal R\leq4.250668911110043857.
$$
Our upper bound is stronger than theirs, while their lower bound is stronger than ours.
Combining their lower bound with our upper bound reduces the additive gap to less than $0.00000187$.
Alpern et al.~\cite{AlpernDuHanLeone2026Rendezvous} also expressed $\mathcal R$ as an absolutely convergent series of rational numbers with an explicit error bound.
It remains open whether $\mathcal R$ admits a closed-form expression.

\begin{table}[t]
\centering
\scriptsize
\setlength{\tabcolsep}{2pt}
\resizebox{\columnwidth}{!}{%
\begin{tabular}{@{}lccccccc@{}}
\hline
& \shortstack{Alpern\\1995} & \shortstack{Alpern-Gal\\1995} & \shortstack{Anderson-Essegaier\\1995} & \shortstack{Baston\\1999} & \shortstack{Uthaisombut\\2006} & \shortstack{Han et al.\\2008} & \shortstack{van Berkum\\2015}\\
& \cite{Alpern1995RendezvousSearch} & \cite{AlpernGal1995Distinguishable} & \cite{AndersonEssegaier1995Indistinguishable} & \cite{Baston1999TwoProblems} & \cite{Uthaisombut2006Rendezvous} & \cite{HanDuVeraZuluaga2008} & \cite{vanBerkum2015LowerBounds}\\
\hline
UB & $5$ & -- & $4.5678$ & $4.4182$ & $4.3931$ & $\ubOLD$ & --\\
LB & -- & $3.25^{a}$ & -- & -- & $3.9546^{b}$ & $\lbOLD$ & $4.1996^{c}$\\
\hline
\end{tabular}%
}
\caption{Historical upper and lower bounds for symmetric rendezvous on the line, with initial distance $2$. Only new contributions are displayed. $^{a}$ Asymmetric optimum. $^{b}$ Initially proved for grid strategies; Han et al. established their sufficiency. $^{c}$ Approximate numerical value reported in a Master's thesis.}
\label{tab:historical-rendezvous-bounds}
\end{table}

%------------------------------------------------------------------------------------------
\subsection{New Contributions, Significance \& Paper Organization}
%------------------------------------------------------------------------------------------

In this work, we improve both bounds of Han et al.~\cite{HanDuVeraZuluaga2008}, proving that $\lbnew<\mathcal R<\ub$.
This reduces the additive gap between our bounds to less than $\ublbNEWgaprounded$.
In particular, our lower bound also refutes their conjecture that $\mathcal R=4.25$.
Beyond these numerical improvements, our work makes three main contributions:
an upper-bound approach based on hitting families, a lower-bound approach
based on revealed information, and a structural characterization of the
optimal rendezvous value through \emph{uniform hitting algorithms}.
Next we elaborate briefly on these three fronts. 

For upper bounds, we revisit previous approaches in which agents repeatedly sample movements from a finite collection. In order to allow resampling, these movements must guarantee that, whenever rendezvous fails, the agents return to their initial distance. We introduce a stronger restriction by introducing \emph{hitting families}, in which any two distinct movements guarantee rendezvous. This restriction allows us to search systematically for larger families, including movements of different lengths. We develop this approach in Section~\ref{sec:Upper-Bounds Machinery}.
For lower bounds, we extend the revealed-information approach of previous works by allowing the agents to continue their movements for additional steps before their locations are revealed. This gives rise to a stronger relaxation of the original problem, for which we obtain improved lower bounds using the semidefinite programming techniques of Han et al.~\cite{HanDuVeraZuluaga2008}. An additional difficulty is to certify the resulting numerical lower bound exactly. In particular, verifying positive semidefiniteness of the matrices obtained from numerical optimization requires a separate mathematical argument. We provide such a verification for our lower-bound certificate, without relying on numerical eigenvalue calculations.
We give the details in Section~\ref{sec:Lower-Bounds Machinery}.

We also establish the first part of a conjecture of Han
et al.~\cite{HanDuVeraZuluaga2008}, who conjectured that the
optimal rendezvous value can be approached arbitrarily closely
by their $n$-Markovian strategies.
In fact, we establish the stronger result that the movements
can be restricted to finite hitting families of distinct movements
of equal length, sampled uniformly. Thus, not only is periodic
resampling sufficient to approach the optimal rendezvous value,
but we can also impose the hitting property and avoid optimizing
the probability distribution over the movements.
As a byproduct of our arguments, we also show that all of our newly reported upper bounds (along with any rendezvous algorithm based on hitting families) can be simulated by hitting families of distinct movements equipped with the uniform distribution with an arbitrarily small extra additive cost. 
We establish this result in Section~\ref{sec:UniformDistributionsSuffice}.

We conclude by briefly comparing our approaches with those of Alpern et al.~\cite{AlpernDuHanLeone2026Rendezvous}.
For their upper bound in the fourth version of their preprint, they also use a strategy in which the agents resample independently in every epoch.
Our approach is based on the construction of hitting families, in which any two distinct movements guarantee rendezvous.
For their lower bounds, they also utilize the rendezvous problem with a common orientation, together with additional constraints on the continuation of the agents' movements.
Our approach introduces a hierarchy of relaxations in which the agents execute additional moves before their locations are revealed.
Our structural result, in turn, establishes the sufficiency of uniform distributions over hitting families of distinct movements of equal length.
Both of our frameworks, as well as our structural result, were already presented in an earlier version of this work submitted for review on 25 October 2026.

%=====================================================
%=====================================================
%=====================================================
%=====================================================
\section{Preliminaries}
\label{sec:preliminaries}
%=====================================================
%=====================================================
%=====================================================
%=====================================================

In this section we introduce the notation used throughout the paper, formally define the symmetric rendezvous problem on the line, and recall the results from previous work that will be needed in our analysis. 
We then state our main results and explain how our approaches differ from the previously known techniques.

%------------------------------------------------------------------------------------------
\subsection{Notation}
\label{sec:notation}
%------------------------------------------------------------------------------------------
For every positive integer $l$, let
$
\mathcal X_l=\{-1,+1\}^{l},
$
and let
$
\mathcal X=\bigcup_{l\geq 1}\mathcal X_l.
$
For $x=(x_1,\ldots,x_\ell)\in\mathcal X_\ell$, we write $|x|=\ell$, and we define its displacement by
$
D^x(t)=\sum_{r=1}^t x_r
$,
where $t=1,\ldots,\ell,$
and set $D^x(0)=0$. When the movements are indexed as $x^1,x^2,\ldots$, we abbreviate $D^{x^i}(t)$ by $D^i(t)$.

The all-zero and all-one vectors (column matrices) will be denoted by $\bzero, \bone$ respectively (and their dimension will be self-evident from the content). 
We also abuse notation, and we write $X\geq \bzero$ to denote that all entries of matrix $X$ are non-negative. As is standard in the literature, we write $X\succeq\bzero$ and $X\succ\bzero$ to denote that $X$ is positive semidefinite and positive definite, respectively, i.e., $X$ is symmetric and all its eigenvalues are non-negative and positive, respectively.

For $p\in \reals^n$, we denote by $\|p\|_k$ its $\ell_k$-norm, that is $\|p\|_k= \left(\sum_{i=1}^n |p_i|^k\right)^{1/k}$. 
%Thus, for every $x\in \mathcal X_l$, we also have $|x|=\|x\|_k^k$, for every $k\in \naturals$. 
We also introduce notation 
$\Delta_n=\{p\in \reals^n: ~\|p\|_1=1~\&~p\geq\bzero\}$
for the probability simplex in $\reals^n$.

%------------------------------------------------------------------------------------------
\subsection{Problem Definition \& Previously Known Results}
\label{sec:problemdefinition}
%------------------------------------------------------------------------------------------

We consider the \emph{Symmetric Rendezvous Problem on the Line}. 
In this problem, a \emph{movement} is a function
$
f:\mathbb R_{\geq 0}\rightarrow\mathbb R
$
such that $f(0)=0$ and
$
|f(t)-f(t')|\leq |t-t'|
$
for every $t,t'\geq 0$. A feasible solution to the problem is a probability distribution $\mathcal D$ over movements which is \emph{reflection-invariant}, that is, $f$ and $-f$ have the same distribution when $f\sim\mathcal D$.

Consider two independent samples $f_1,f_2\sim\mathcal D$. We define the \emph{rendezvous time} of $f_1,f_2$ as

$$
T(f_1,f_2)
=
\inf\left\{
t\geq 0:
f_1(t)-f_2(t)=2
\right\}.
$$
The performance of $\mathcal D$ is its expected rendezvous time
$
R_{\mathcal D}
=
\Ex_{f_1,f_2\sim\mathcal D}\left[T(f_1,f_2)\right],
$
where we use the convention $\inf\emptyset=+\infty$.
Our objective is to determine the symmetric rendezvous value
$$
\mathcal R=\inf_{\mathcal D}R_{\mathcal D},
$$
where the infimum is taken over all feasible distributions $\mathcal D$.

We next explain the model represented by the above definition. Two agents are initially placed at distance $2$ on the real line, and this distance is known to them. Without loss of generality, their initial positions are $-1$ and $1$. A movement $f$ specifies the displacement of an agent from its initial position, and the Lipschitz condition above restricts their speed to at most one.
Rendezvous occurs at the first time when the two agents occupy the same point of the line. Thus, if the agents follow movements $f_1$ and $f_2$, their positions at time $t$ are $-1+f_1(t)$ and $1+f_2(t)$, respectively, and rendezvous occurs precisely when
$
-1+f_1(t)=1+f_2(t),
$
or equivalently when
$
f_1(t)-f_2(t)=2.
$
Therefore, $T(f_1,f_2)$ is the first time that the relative displacement $f_1(t)-f_2(t)$ becomes equal to $2$.
The agents do not have a common perception of direction, which explains the requirement that $\mathcal D$ assigns the same distribution to a movement and its reflection. They cannot see each other before rendezvous and they are required to run the same randomized algorithm (hence the name \emph{symmetric}), from which they draw their movements independently.
Finally, the agents share a common clock, and hence their movements are measured with respect to the same time parameter and may be synchronized.

The following result of Han et al.~\cite{HanDuVeraZuluaga2008} considerably simplifies the space of feasible solutions.

\begin{lemma}[Han et al.~\cite{HanDuVeraZuluaga2008}]
\label{lem:gridreduction}
In the definition of $\mathcal R$, it is sufficient to consider distributions over movements that have unit speed at all times and may change direction only at integer times.
\end{lemma}
We may therefore identify a movement with an infinite sequence
$
x=(x_1,x_2,\ldots)\in\{-1,+1\}^{\mathbb N},
$
where $x_i$ specifies the direction of movement during the time interval $[i-1,i]$. Hence, the displacement after $t$ time units is
$
D^x(t).%\sum_{i=1}^t x_i.
$
It follows that for movements $x\in \mathcal X_l$ and $y\in \mathcal X_m$, we can calculate their rendezvous time as 
$$
T(x,y)
=
\min\left\{
t\in\{1,\ldots,\min\{l,m\}\}:
D^x(t)-D^y(t)=2
\right\},
$$
with $T(x,y)=+\infty$ if the set above is empty.
In this representation of movements, the reflection of $x$ is $-x$, and a feasible solution is a distribution $\mathcal D$ over $\{-1,+1\}^{\mathbb N}$ such that $x$ and $-x$ have the same distribution when $x\sim\mathcal D$.
Equivalently, a movement can be generated sequentially. After the first $t$ moves have been performed, the distribution $\mathcal D$ induces a distribution for the next move in $\{-1,+1\}$ conditional on the previous $t$ moves. Thus, an agent may use its entire movement history when choosing its next direction. Both agents use the same probabilistic rule, with independent randomness, until rendezvous occurs.

Most previous upper-bound constructions use a finitely supported
distribution over finite movement patterns, from which the agents
repeatedly sample until rendezvous. The construction of Braun and
Wierman~\cite{BraunWierman2019Bayesian} implicitly establishes that
such finite periodic strategies suffice to approach the optimal
rendezvous value, as we explain in the next subsection.
Nevertheless, finding good finite strategies has two components. 
First, one has to determine a good collection of movements and second, one has to identify a good probability distribution over them. Both components quickly
become difficult as the length of the movement patterns increases.
In this work we revisit both questions. In particular, our
structural theorem shows that we may restrict attention to hitting
families of distinct movements of equal length, sampled uniformly,
without compromising optimality.

To the best of our knowledge, prior to this work the strongest published bounds on the symmetric rendezvous value were due to Han et al.~\cite{HanDuVeraZuluaga2008}, who proved that
$
\lbOLD\leq \mathcal R\leq \ubOLD.
$
Based on their numerical results, they further conjectured that
$
\mathcal R=4.25.
$
In the next section we present our new upper and lower bounds. Along the way, we compare the techniques used to obtain the previous bounds with the methods developed in this work.

%------------------------------------------------------------------------------------------
\subsection{New Results Made Formal \& Comparison to Previous Techniques}
\label{sec:ResultsMadeFormal}
%------------------------------------------------------------------------------------------

\paragraph{Tighter Upper and Lower Bounds:}
One of our new contributions is an improvement on both fronts of upper and lower bounds.
\begin{theorem}
\label{thm:newbounds}
The optimal symmetric rendezvous value $\mathcal R$ satisfies
\begin{align*}
\mathcal R &> \lbnewfrac = \lbnewexact \\
\mathcal R &< \ubcert
\end{align*}
%$\lb \leq \mathcal R \leq \ub.$
\end{theorem}
We prove the upper bound of Theorem~\ref{thm:newbounds} in Section~\ref{sec:Upper-Bounds Machinery}, and the lower bound in Section~\ref{sec:Lower-Bounds Machinery}.
While the numerical improvements in Theorem~\ref{thm:newbounds} over the bounds of Han et al.~\cite{HanDuVeraZuluaga2008} are modest in absolute terms, together they considerably reduce the uncertainty about the value of $\mathcal R$. In particular, the additive gap between the two bounds decreases from $\ublbOLDgap$ to approximately $\ublbNEWgap$.

Our lower bound also applies to the symmetric rendezvous problem
on the line with unknown initial distance, studied by Klimm
et al.~\cite{KlimmSagnolSkutellaTran2022Competitive}.
In particular, by scaling, our result implies a lower bound
of $\lbnew d$ on the worst-case expected rendezvous time over
the initial orientations when the initial distance is $2d$.

We first compare our upper-bound approach with that of Han et al.~\cite{HanDuVeraZuluaga2008}. Their $n$-Markovian strategies are specified by a collection of movements of length $n$ and a probability distribution over them. 
The agents independently sample movements from this distribution and execute them for at most $n$ time units. We call each such execution an \emph{epoch}. If rendezvous is not realized during an epoch, the agents independently sample new movements, and the process is repeated.
For this construction to have finite expected rendezvous time, every pair of movements that fails to realize rendezvous must return the agents to their initial relative distance (but not necessarily to their original placements). Han et al. call families satisfying this property \emph{distance preserving}.
In particular, the distance-preserving condition allows two distinct movements to fail to realize rendezvous. For example, the support of the upper-bound construction of Han et al.~\cite{HanDuVeraZuluaga2008} contains the movements
\begin{align*}
x& =(1,-1,-1,-1,-1,1,1,1,1,1,1,-1,1,1,1), \\
y&=(1,-1,-1,-1,-1,1,1,1,1,1,1,1,-1,1,1).
\end{align*}
Suppose that the agents start at $-1$ and $1$, and execute $x$ and $y$, respectively. Their distance at time $t$ is $2+D^y(t)-D^x(t)$, and for $t=0,\ldots,15$ these distances are
$$
(2,2,2,2,2,2,2,2,2,2,2,2,4,2,2,2).
$$
Hence, the agents never meet during these movements, but at time $15$ their distance is again $2$.

In our approach we restrict distance-preserving families further, by requiring that every two distinct movements result in rendezvous no later than the end of the shorter movement. We call these collections \emph{hitting families}. Consequently, two agents using a hitting family fail to meet during an epoch only when they sample the same movement, in which case they remain at their initial relative distance and can resample. Although we impose a stronger restriction, it is precisely this property that allows us to search more systematically for good collections of movements. In particular, we can test whether a new movement is compatible with an existing family, identify the movements that prevent its insertion, and modify the family accordingly. The probability distribution is then optimized over the new family. Unlike the fixed-length generators of Han et al., our hitting families may contain movements of different lengths, a possibility already considered in earlier upper-bound work~\cite{Uthaisombut2006Rendezvous}. We explain the construction and the computer-assisted upper bound in Section~\ref{sec:Upper-Bounds Machinery}.

For a hitting family $S$ and a reflection-invariant probability
distribution $p$ over $S$, we denote by $\mathcal A(S,p)$ the
algorithm in which the agents independently sample movements
from $S$ according to $p$, and resample after every unsuccessful
epoch. In particular, our new upper bound is obtained by
constructing a specific hitting family $S$ and a distribution
$p$ over it such that
$
R_{\mathcal A(S,p)}\approx \ub.
$
We formally define hitting algorithms in
Section~\ref{sec:UpperBoundsTheoryHere}.

For the lower bounds, our starting point is the revealed-information approach of Alpern~\cite{Alpern2007RevealedInformation}, where the agents are given information about their locations after a prescribed number of moves. Such information can only help the agents rendezvous, and hence the resulting problem gives a lower bound for the original one. Our contribution is a new family of these relaxations, parameterized by two integers $T$ and $k$. The agents first execute $T$ moves. If they have followed the same movements, they are again at their initial distance and resample. Otherwise, they continue for another $k$ moves before their locations are revealed. In this way, the additional movements retain information about the unsuccessful search that is lost if revelation occurs immediately.
For each choice of $T$ and $k$, we obtain a finite fractional quadratic optimization problem, which we further relax using the semidefinite programming techniques of Han et al.~\cite{HanDuVeraZuluaga2008}. In particular, we obtain lower bounds for $T=\lbT$, $k=\lbK$, and for $T=\lbTnew$, $k=\lbKnew$.
Using the latter relaxation, together with the reflection invariance of feasible distributions and a necessary condition for optimality, we establish the lower bound of Theorem~\ref{thm:newbounds}.
All our lower bounds are verified using exact rational arithmetic. 
The main novelty in our lower-bound formulation is therefore the revelation mechanism, rather than the additional semidefinite relaxation argument required, which follows the approach of Han et al.~\cite{HanDuVeraZuluaga2008}. Another contribution of ours concerns the rigorous verification of the numerical lower bound. 
Our result is accompanied by an exact rational certificate, including a rigorous verification of positive semidefiniteness.
Moreover, the formulation is not limited to these parameter values. Rather, it provides a hierarchy of lower-bound problems for arbitrary $T\geq1$ and $k\geq0$, allowing stronger bounds to be sought by considering longer movements and later revelation. We develop this framework in Section~\ref{sec:Lower-Bounds Machinery}.

\paragraph{New Structural Results:}
The upper-bound approaches discussed above, including our hitting algorithms, require choosing both a finite family of movements and a probability distribution over them. Although the probabilities can be optimized once a family is fixed, identifying a good family remains challenging, especially since changing the movements also changes the distribution that gives the best performance. This raises the question of whether the search for optimal rendezvous can be restricted to families equipped with a prescribed distribution. We answer this in the positive. 
Recall that $\mathcal A(S,p)$ denotes the hitting algorithm
defined by a family $S$ and a probability distribution $p$
over its movements. Our next theorem shows that we can restrict
$p$ to be uniform without compromising optimality.
\begin{theorem}
\label{thm:uniformdistributions}
There is a sequence of finite hitting families
$S_j\subseteq\mathcal X_{\ell_j}$ such that, for
$u_j=\tfrac{1}{|S_j|}\bone$,
$$
\lim_{j\to\infty}R_{\mathcal A(S_j,u_j)}=\mathcal R.
$$
\end{theorem}

Han et al.~\cite{HanDuVeraZuluaga2008} conjectured that the optimal expected rendezvous time of their $n$-Markovian strategies converges to $\mathcal R$ as $n$ tends to infinity, and that $\mathcal R=4.25$.
In Section~\ref{sec:UniformDistributionsSuffice}, we establish the first assertion in a stronger form, while the second assertion is refuted both by Alpern et al.~\cite{AlpernDuHanLeone2026Rendezvous} and by Theorem~\ref{thm:lowerbound}.

We next explain how our theorem compares to a construction of Braun and Wierman~\cite{BraunWierman2019Bayesian}. Consider a feasible distribution $\mathcal D$ with finite expected rendezvous time $R_{\mathcal D}$, and let $\tau$ denote the rendezvous time of two independent samples from $\mathcal D$. Braun and Wierman considered a strategy in which the agents execute the first $d$ moves sampled from $\mathcal D$, reverse these moves to return to their starting positions, and then independently resample if rendezvous has not occurred. They showed that the expected rendezvous time of this strategy equals
$$
\frac{
\Ex_{\mathcal D}[\min\{\tau,d\}]
+d\Pr_{\mathcal D}(\tau>d)
}{
1-\Pr_{\mathcal D}(\tau>d)
}.
$$
Although Braun and Wierman did not explicitly establish the convergence of this expression, we observe that
$$
d\Pr_{\mathcal D}(\tau>d)
\leq
\Ex_{\mathcal D}[\tau\mid\tau>d]
\Pr_{\mathcal D}(\tau>d)
\longrightarrow 0,
$$
since $R_{\mathcal D}$ is provably finite. Consequently, their construction already implies that finite periodic strategies can approach the optimal rendezvous value arbitrarily closely.

Our theorem establishes a stronger result. In particular, Braun and Wierman's construction utilizes distance-preserving movements. 
We prove that we may impose the additional hitting property, 
i.e. that every two distinct movements result in rendezvous
and moreover restrict attention to distinct movements of equal length, sampled uniformly. Thus, finding nearly optimal rendezvous algorithms requires only choosing suitable hitting families, without having to optimize their probability distributions.
In particular, applying our construction to the hitting family and probability distribution used to establish Theorem~\ref{thm:upperbound}, we obtain a sequence of uniform hitting algorithms whose expected rendezvous times converge to our new upper bound.

More generally, this result suggests that combinatorial constructions of hitting families may provide an alternative approach to the problem. 
The proof is based on two constructions. First, given an arbitrary rendezvous algorithm, we construct a hitting family by considering its movements up to a sufficiently large time, and extending them so that any two distinct movements guarantee rendezvous. We show that the resulting hitting algorithm can approach the expected rendezvous time of the original algorithm arbitrarily closely. Next, given a hitting family and a probability distribution over it, we construct a new hitting family by concatenating prescribed numbers of its movements in all possible orders. Then, we show that sampling uniformly from this new family gives an expected rendezvous time arbitrarily close to that of the original hitting algorithm. We prove the theorem in Section~\ref{sec:UniformDistributionsSuffice}.

%=====================================================
%=====================================================
%=====================================================
%=====================================================
\section{Upper-Bounds Machinery}
\label{sec:Upper-Bounds Machinery}
%=====================================================
%=====================================================
%=====================================================
%=====================================================

In this section we prove the following upper bound on the symmetric rendezvous value.
\begin{theorem}
\label{thm:upperbound}
The symmetric rendezvous value satisfies
$
\mathcal R<\ubcert.
$
\end{theorem}
The previous best published upper bound, due to Han et al.~\cite{HanDuVeraZuluaga2008}, was $\ubOLD$. While the numerical improvement in Theorem~\ref{thm:upperbound} is modest in absolute terms, it is more significant relative to the conjectured value $\mathcal R=4.25$. In particular, the gap between the upper bound and $4.25$ decreases from $0.0074$ to approximately $\ubconjecturegap$.
Nevertheless, we consider the framework developed to obtain this bound to be a more significant contribution. We describe this framework in the next section.

%------------------------------------------------------------------------------------------
\subsection{Hitting Families of Movements \& Hitting Algorithms}
\label{sec:UpperBoundsTheoryHere}
%------------------------------------------------------------------------------------------

%Structural reduction and finite strategies \\
%Optimization formulation \\
%Computational search \\
%Certified upper bound \\

We call a finite set
$
S=\{x^1,\ldots,x^k\}\subseteq\mathcal X
$
a \emph{hitting family} if
\begin{enumerate}[(i)]
\item $S$ is closed under antipodes, that is,
$
x^i\in S
$
if and only if 
$
-x^i\in S;
$
\item for every $i\neq j$,
$
T(x^i,x^j)\in\integers
$, 
that is $T(x^i,x^j)$ is finite. 
\end{enumerate}
Thus, every two distinct movements in a hitting family result in rendezvous no later than the end of the shorter movement.
Notice that the movements in a hitting family are not required to have the same length. This differs from the $n$-generator framework of Han et al.~\cite{HanDuVeraZuluaga2008}, where all movements have the same length, and in which distinct movements may not result in rendezvous. 

Let $p=(p_1,\ldots,p_k)\in \Delta_k$ be a probability distribution over $S$.
We call $p$ \emph{reflection-invariant} if
$
p_i=p_j
$
whenever
$x^j=-x^i$.
For a hitting family $S$ and a reflection-invariant probability distribution $p$ over $S$, we define the \emph{Hitting Algorithm} $\mathcal A(S,p)$ as follows. 
As before, an \emph{epoch} consists of executing independently sampled movements until rendezvous or until the movements terminate. 
At the beginning of every epoch, each agent independently samples a movement from $S$ according to $p$.

Suppose that the two sampled movements are $x^i$ and $x^j$. If $i\neq j$, then the agents rendezvous during the epoch by the definition of a hitting family. If $i=j$, then both agents have identical displacements throughout the movement, and hence remain at distance $2$. After $\|x^i\|_1$ time units, they independently sample new movements from $S$ according to $p$, and a new epoch begins.

Since $S$ is closed under antipodes and $p$ is reflection-invariant, the movements generated by $\mathcal A(S,p)$ have a reflection-invariant distribution.
Thus, $\mathcal A(S,p)$ is a feasible symmetric rendezvous algorithm.
Moreover, an epoch is unsuccessful precisely when the
two agents sample the same movement. That event has probability $\|p\|_2^2<1$.
Since the agents resample independently after every unsuccessful epoch, and the duration of each epoch is bounded, rendezvous occurs with probability one
and has finite expected time.

For a hitting family $S=\{x^1,\ldots,x^k\}$, we define its \emph{hitting matrix} $M^S$ as the $k \times k$ matrix
\begin{equation}
\label{equa:hittingmatrix}
M^S_{ij}
=
\begin{cases}
T(x^i,x^j), & i\neq j,\\[1ex]
\|x^i\|_1, & i=j,
\end{cases}
\end{equation}
indexed by movements in $S$. 
Thus, $M^S_{ij}$ is the time elapsed in an epoch conditional on the agents sampling $x^i$ and $x^j$. If $i\neq j$, this is their rendezvous time. If $i=j$, rendezvous does not occur during the epoch, and the hitting matrix records the time elapsed. 

\begin{lemma}
\label{lem:rationalrend}
Let $S$ be a hitting family and let $p$ be a symmetric probability distribution over $S$. Then
$$
R_{\mathcal A(S,p)}
=
\frac{p^\top M^S p}
{1-\|p\|_2^2}.
$$
\end{lemma}
The proof is given in Appendix~\ref{app:rationalrend}.
The fractional expression in Lemma~\ref{lem:rationalrend} follows the renewal calculation used by Han et al.~\cite{HanDuVeraZuluaga2008} for distance-preserving strategies. 
In our setting, the hitting property implies that an epoch fails precisely when the agents sample the same movement. 
Consequently, the matrix recording unsuccessful pairs is the identity, and the denominator is the probability of rendezvous in one epoch.

%------------------------------------------------------------------------------------------
\subsection{A Systematic Construction of Hitting Families}
\label{sec:SystematicConstruction}
%------------------------------------------------------------------------------------------

In this section we describe a systematic way of constructing hitting families and use it to establish that $\mathcal R<4.25067314$.
This bound is obtained starting with movements of length $d=47$ and extending them to a hitting family whose movement lengths range from $47$ to $66$, with a final support size of $40{,}706{,}538$.
Although this is not our strongest upper bound, the construction illustrates how hitting families giving small expected rendezvous times can be obtained.
A stronger upper bound is established in the next section.

In view of Lemma~\ref{lem:rationalrend}, obtaining small expected rendezvous times amounts to identifying a hitting family $S$ and a reflection-invariant probability distribution $p$ over $S$ so as to minimize 
$(p^\top M^S p)/(1-\|p\|_2^2)$.
The difficulty in doing so is twofold, as we need to determine both the support of the distribution, which in addition is required to be a hitting family, and the
probabilities assigned to its movements.

Our approach is to first simplify the problem in two ways.
For a given $d\in\naturals$, we allow the support of the distribution to be any subset of $\mathcal X_d$ closed under antipodes (not just hitting families), and we replace the fractional objective by a quadratic one.
The resulting objective does not give an expected rendezvous time, both because the movements need not form a hitting family and because the cost of resampling after unsuccessful epochs is not taken into account.
Nevertheless, as we show in Appendix~\ref{app:QuadraticConvergence}, the optimal value of the resulting optimization problem approaches $\mathcal R$ as $d$ tends to infinity.
Moreover, the quadratic problem is much more amenable to efficient heuristics, allowing us to identify promising families of movements.
Then we extend the movements to obtain hitting families and reoptimize the corresponding probabilities with respect to the original objective.

More specifically, our construction consists of the following three steps.
\begin{enumerate}
    \item Identify a family $S_d\subseteq\mathcal X_d$ and
    a reflection-invariant probability distribution $p_d$
    over $S_d$ by heuristically minimizing the quadratic objective $p^\top M_dp$
    (Section~\ref{sec:ChoosingMovements}).
    \item Extend the movements in $S_d$ to obtain a hitting family $\widehat S_d$ of the same cardinality, while
    preserving their respective probabilities
    (Section~\ref{sec:HittingClosure}).
\item Reoptimize the probability distribution over $\widehat S_d$, this time with respect to the original objective, so as to obtain a valid upper bound on $\mathcal R$ by Lemma~\ref{lem:rationalrend} (Section~\ref{sec:ReoptimizingDistribution}).
\end{enumerate}
The advantage of this approach is that we only optimize the original objective once a hitting family has been identified, whose cardinality, as our numerical results demonstrate, is considerably smaller than that of $\mathcal X_d$.

Next we describe the individual components of our construction, before presenting the algorithm in its entirety.

%------------------------------------------------------------------------------------------
\subsubsection{Choosing the Movements and Their Probabilities}
\label{sec:ChoosingMovements}
%------------------------------------------------------------------------------------------

In this section we describe a heuristic for identifying families $S_d\subseteq\mathcal X_d$ and probability distributions $p_d$ over $S_d$, which we subsequently use to construct hitting algorithms with small expected rendezvous times.
We construct the families $S_d$ and their associated probability distributions $p_d$ inductively in $d$, starting with $d=8$.
For every $d\in\naturals$, we define the $2^d\times 2^d$ matrix $M_d$, indexed by the movements in $\mathcal X_d$, as follows.
$$
M_d(x,y)=
\begin{cases}
T(x,y), & T(x,y)\leq d,\\
2d+3, & \mbox{otherwise}.
\end{cases}
$$
In particular, $M_d(x,x)=2d+3$ for every
$x\in\mathcal X_d$ (and we explain the chosen penalty value further below). 
We are therefore interested in the following quadratic optimization problem.
\begin{equation}
\label{equa:auxiliaryquadratic}
\begin{aligned}
\min\quad & p^\top M_d p\\
\mbox{s.t.}\quad
& p\in\Delta_{2^d},\\
& p(x)=p(-x), \quad x\in\mathcal X_d.
\end{aligned}
\end{equation}

Since the number of variables in~\eqref{equa:auxiliaryquadratic} grows exponentially in $d$, we do not attempt to solve the problem optimally.
Instead, we employ a heuristic for obtaining a feasible solution $p_d$ of small objective value.
We denote by $S_d$ the support of $p_d$, and set
$$
A(d):=p_d^\top M_dp_d,~~
K:=|S_d|/2.
$$

The value $2d+3$ assigned to pairs of movements that do not result in a rendezvous within $d$ steps serves as a penalty for unsuccessful rendezvous.
Assigning a large penalty to such pairs encourages rendezvous within the first $d$ steps, with the intention of obtaining families that are easier to extend to hitting families.
Our choice of $2d+3$ is motivated by the fact that any family $S\subseteq\mathcal X_d$ closed under antipodes can be extended to a hitting family $\widehat S\subseteq\mathcal X_{2d+3}$, as we show in Lemma~\ref{lem:CommonHittingExtension} in Appendix~\ref{app:CommonHittingExtension}.
We utilize this property in Algorithm~\ref{alg:HittingClosure} of Section~\ref{sec:HittingClosure} to construct hitting families for which the quadratic objective in~\eqref{equa:auxiliaryquadratic} provides an upper bound on the expected duration of an epoch, without changing the probabilities assigned to the original movements.
Our choice of objective is further motivated by the fact that, denoting by $\alpha_d$ the optimal value of~\eqref{equa:auxiliaryquadratic}, we have $\lim_{d\to\infty}\alpha_d=\mathcal R$, as we show in Lemma~\ref{lem:QuadraticConvergence} in Appendix~\ref{app:QuadraticConvergence}.

We next describe our heuristic for computing $S_d$ and $p_d$, given an initial reflection-invariant probability distribution $q$ over $\mathcal X_d$.
For every $x\in\mathcal X_d$, we use an estimate $C_p(x)$ of the expected rendezvous time when one agent samples uniformly from $\{x,-x\}$ and the other according to the current probability distribution $p$.
The estimate accounts for the earliest possible rendezvous time over all extensions of two distinct sampled movements, as well as for repeated sampling when the movements are identical.
In Appendix~\ref{app:SelectMovements} we describe how we compute these estimates and use them to modify the probability distribution.
We use a small positive tolerance $\epsilon$ when deciding whether additional movements should be included in $S$.
\begin{algorithm}[H]
\caption{Choosing the movements and their probabilities ($\operatorname{SelectMovements}$)}
\label{alg:SelectMovements}
\renewcommand{\algorithmicrequire}{\textbf{Input:}}
\renewcommand{\algorithmicensure}{\textbf{Output:}}
\begin{algorithmic}[1]
\REQUIRE A dimension $d$ and an initial reflection-invariant probability distribution $q$ over $\mathcal X_d$.
\ENSURE A reflection-invariant probability distribution $p_d$ with support $S_d$.
\STATE $S\gets\operatorname{supp}(q)$, $p\gets q$
\STATE Modify $p$ over $S$ using the estimates $C_p(x)$.
\FOR{$i=1,2$}
    \STATE $U\gets\{x\in\mathcal X_d\setminus S: C_p(x)\leq\sum_{y\in S}p(y)C_p(y)-\epsilon\}$
    \STATE \textbf{if} $U=\emptyset$ \textbf{then break}
    \STATE $S\gets\operatorname{supp}(p)\cup U$
    \STATE Modify $p$ over $S$ using the estimates $C_p(x)$.
\ENDFOR
\STATE Apply a descent method to $p^\top M_dp$ over $S$.
\STATE Obtain $p_d$ by rounding and normalizing the probabilities.
\STATE \textbf{return} $(\operatorname{supp}(p_d),p_d)$
\end{algorithmic}
\end{algorithm}

We apply Algorithm~\ref{alg:SelectMovements} inductively in $d$, starting with the uniform distribution over $\mathcal X_8$.
Having computed $S_{d-1}$ and $p_{d-1}$, we initialize the heuristic by assigning probability $p_{d-1}(x)/2$ to each of the two extensions of every movement $x\in S_{d-1}$, and probability zero to all other movements.
Importantly, identifying additional movements in Algorithm~\ref{alg:SelectMovements} does not require enumerating $\mathcal X_d$.
As we describe in Appendix~\ref{app:SelectMovements}, we use lower bounds on $C_p(x)$ that allow us to discard all extensions of certain prefixes.

%------------------------------------------------------------------------------------------
\subsubsection{Computing a Hitting Closure}
\label{sec:HittingClosure}
%------------------------------------------------------------------------------------------

For a family $S\subseteq\mathcal X_d$, we call two distinct movements in $S$ \emph{compatible} if rendezvous occurs no later than $d$, regardless of which movement is executed by the left or the right agent.
More generally, for two movements of different lengths, we require that rendezvous occurs no later than the end of the shorter movement.
A single movement is \emph{compatible with a family} if it is compatible with every movement in the family other than itself, including its antipode if the latter belongs to the family.

Next we describe a greedy-type algorithm that, given a nonempty family $S\subseteq\mathcal X_d$ closed under antipodes, constructs a hitting family $\widehat S$, which we call a \emph{hitting closure} of $S$, by extending each of the movements in $S$.
Recall that Lemma~\ref{lem:CommonHittingExtension} already provides a construction of such a family whose movements are all of length $2d+3$.
However, since our objective is to obtain small expected rendezvous times, the motivation behind our greedy choice is to extend pairs of incompatible movements so that they result in a rendezvous as early as possible.
At the same time, in view of our choice of $M_d$ in Section~\ref{sec:ChoosingMovements}, we would like to guarantee that no movement in the resulting family has length exceeding $2d+3$.

\begin{algorithm}[H]
\caption{Construction of a hitting closure}
\label{alg:HittingClosure}
\renewcommand{\algorithmicrequire}{\textbf{Input:}}
\renewcommand{\algorithmicensure}{\textbf{Output:}}
\begin{algorithmic}[1]
\REQUIRE A nonempty family $S\subseteq\mathcal X_d$ closed under antipodes.
\ENSURE A hitting closure $\widehat S$ of $S$ whose movements have length at most $2d+3$.
\STATE $\widehat S\gets S$
\WHILE{$\widehat S$ is not a hitting family}
    \STATE $P\gets\{(x,y)\in\widehat S\times\widehat S:~x\neq y,~T(x,y)=+\infty\}$
    \FORALL{$(x,y)\in P$}
        \STATE Let $t(x,y)$ be the first rendezvous time obtained by extending $x$ with $+1$ moves and $y$ with $-1$ moves.
    \ENDFOR
    \STATE Choose $(x,y)\in P$ minimizing $t(x,y)$, breaking ties lexicographically on the ordered pair of prefixes of length $d$.
    \STATE Extend $x$ with $+1$ moves and $y$ with $-1$ moves, if necessary, up to length $t(x,y)$.
    \STATE Extend their antipodes accordingly, extending each movement at most once in this iteration.
\ENDWHILE
\IF{$\max_{x\in\widehat S}|x|>2d+3$}
    \STATE Replace $\widehat S$ by the hitting closure of $S$ obtained in the proof of Lemma~\ref{lem:CommonHittingExtension}.
\ENDIF
\STATE \textbf{return} $\widehat S$
\end{algorithmic}
\end{algorithm}

The construction extends each movement $x\in S$ to a movement $\widehat x$, possibly leaving it unchanged.
Since all movements in $S$ have the same length, $|\widehat S|=|S|$, and every movement in $\widehat S$ has a unique prefix in $S$.
Notice that the movements in $\widehat S$ are not necessarily of equal length.
Given a family $S\subseteq\mathcal X_d$, we denote by $\ell_{\min}$ and $\ell_{\max}$ the minimum and maximum lengths, respectively, of the movements in its hitting closure $\widehat S$.

Observe that $t(x,y)$ is the earliest possible rendezvous time of any two extensions of $x$ and $y$, since the agents move towards one another as soon as their respective movements terminate.
Hence, Algorithm~\ref{alg:HittingClosure} is greedy in the sense that, at each iteration of the while loop, it chooses an ordered pair of movements whose extension minimizes the increase in the maximum length of the movements in the current family.
When breaking ties, we use the lexicographic order in which $+1$ precedes $-1$.

To see that the algorithm terminates, observe that extending a movement cannot change any of its finite rendezvous times with the other movements in the family.
Moreover, at each iteration, at least one additional rendezvous time becomes finite.
Hence, for $k=|S|$, the while loop terminates with a hitting family after at most $k(k-1)$ iterations.

It also follows that if the input $S$ contains a movement compatible with $S$, then neither that movement nor its antipode is extended during the while loop.
Consequently, provided that the last conditional step of the algorithm is not required, we have $\ell_{\min}=d$ if and only if $S$ contains a movement compatible with $S$.

Although the greedy construction alone does not guarantee that $\ell_{\max}\leq2d+3$, this is guaranteed by the last conditional step of Algorithm~\ref{alg:HittingClosure}, in view of Lemma~\ref{lem:CommonHittingExtension}.
Interestingly, in all our numerical results reported in Table~\ref{tab:SystematicConstruction}, the hitting families obtained by the greedy construction already satisfy $\ell_{\max}\leq2d+3$, and hence the last step of the algorithm was not needed.

The bound on $\ell_{\max}$ allows us to relate the objective in~\eqref{equa:auxiliaryquadratic} to the expected rendezvous time of the resulting hitting algorithm.
Indeed, let $p$ be a feasible solution to~\eqref{equa:auxiliaryquadratic} with support $S$, and let $\widehat p$ be the probability distribution over its hitting closure $\widehat S$ satisfying $\widehat p(\widehat x)=p(x)$ for every $x\in S$.
Since all rendezvous times not exceeding $d$ are preserved and $\ell_{\max}\leq2d+3$, we have $\widehat p^\top M^{\widehat S}\widehat p\leq p^\top M_dp$.
By Lemma~\ref{lem:rationalrend}, and since $\|\widehat p\|_2^2=\|p\|_2^2$, we obtain
$$
\mathcal R\leq R_{\mathcal A(\widehat S,\widehat p)}
\leq\frac{p^\top M_dp}{1-\|p\|_2^2}.
$$
Hence, starting with a feasible solution to~\eqref{equa:auxiliaryquadratic}, we obtain both a hitting family and a valid upper bound on $\mathcal R$.
However, the probabilities assigned to the movements in $\widehat S$ have not been optimized with respect to the expected rendezvous time.
In the next section we describe how we attempt to further improve the upper bound by modifying these probabilities, possibly eliminating some of the movements from the hitting family.

%------------------------------------------------------------------------------------------
\subsubsection{Reoptimizing the Distribution over a Hitting Family}
\label{sec:ReoptimizingDistribution}
%------------------------------------------------------------------------------------------

Given a hitting family $S$ and a reflection-invariant rational probability distribution $p$ over $S$, our objective is now to decrease the expected rendezvous time by modifying only the probabilities of its movements.
In view of Lemma~\ref{lem:rationalrend}, we seek to decrease the value of
$$
f(q)=\frac{q^\top M^S q}{1-\|q\|_2^2}
$$
over all reflection-invariant probability distributions $q$ over $S$, starting with $q=p$.

As in Appendix~\ref{app:SelectMovements}, we solve a sequence of convex quadratic optimization problems to identify descent directions, this time using the gradient of $f$.
For a direction $v$ such that $q+v$ is a feasible distribution, we choose $\alpha\in[0,1]$ minimizing $f(q+\alpha v)$ and replace $q$ by $q+\alpha v$.
Finally, we approximate the resulting distribution by a rational probability distribution $p'$ and retain it only if $f(p')<f(p)$.
Otherwise, we retain $p$.
We denote this procedure by $\operatorname{Reoptimize}(S,p)$.

%------------------------------------------------------------------------------------------
\subsubsection{The Construction and Numerical Results}
\label{sec:ConstructionResults}
%------------------------------------------------------------------------------------------

We are now ready to present our construction in Algorithm~\ref{alg:SystematicConstruction}, which combines the three procedures described in the previous sections.

\begin{algorithm}[H]
\caption{A systematic construction of hitting families}
\label{alg:SystematicConstruction}
\renewcommand{\algorithmicrequire}{\textbf{Input:}}
\renewcommand{\algorithmicensure}{\textbf{Output:}}
\begin{algorithmic}[1]
\REQUIRE An integer $d\geq8$.
\ENSURE A hitting family $\widehat S_d$ and a reflection-invariant probability distribution $p'_d$ over $\widehat S_d$.
\STATE Let $q$ be the uniform probability distribution over $\mathcal X_8$.
\FOR{$j=8,\ldots,d$}
    \STATE $(S_j,p_j)\gets\operatorname{SelectMovements}(j,q)$ (Section~\ref{sec:ChoosingMovements})
    \IF{$j<d$}
        \STATE Set $q(x\sigma)=p_j(x)/2$ for $x\in S_j$ and $\sigma\in\{-1,+1\}$, and zero elsewhere.
    \ENDIF
\ENDFOR
\STATE Compute a hitting closure $\widehat S_d$ of $S_d$ (Section~\ref{sec:HittingClosure}).
\STATE Set $\widehat p_d(\widehat x)=p_d(x)$ for every $x\in S_d$.
\STATE $p'_d\gets\operatorname{Reoptimize}(\widehat S_d,\widehat p_d)$ (Section~\ref{sec:ReoptimizingDistribution})
\STATE \textbf{return} $(\widehat S_d,p'_d)$
\end{algorithmic}
\end{algorithm}

In Table~\ref{tab:SystematicConstruction} we report the numerical results obtained by applying Algorithm~\ref{alg:SystematicConstruction} for $d=8,\ldots,47$.
For every such $d$, we denote by $R_{\mathrm{cl}}(d)$ and $R_{\mathrm{heu}}(d)$ the expected rendezvous times before and after reoptimizing the probability distribution, respectively, and by $K'=|\operatorname{supp}(p'_d)|/2$ the support size of the resulting distribution.

\begin{table}[p]
\centering
\small
\setlength{\tabcolsep}{4pt}
\renewcommand{\arraystretch}{0.96}
\begin{tabular}{rrrcrrr}
\hline
$d$ & $A(d)$ & $K$ & $[\ell_{\min},\ell_{\max}]$
& $R_{\mathrm{cl}}(d)$ & $R_{\mathrm{heu}}(d)$ & $K'$ \\
\hline
8 & 4.79782905 & 13 & $[9,11]$ & 4.36178809 & 4.29013983 & 13 \\
9 & 4.70769166 & 22 & $[10,14]$ & 4.31711711 & 4.28594738 & 22 \\
10 & 4.60816756 & 29 & $[11,15]$ & 4.29610391 & 4.27231645 & 29 \\
11 & 4.52242530 & 44 & $[12,17]$ & 4.28293177 & 4.26545701 & 44 \\
12 & 4.45674232 & 65 & $[12,17]$ & 4.27281469 & 4.26162505 & 65 \\
13 & 4.40752548 & 92 & $[13,19]$ & 4.26882820 & 4.25950038 & 92 \\
14 & 4.36822464 & 137 & $[14,20]$ & 4.26319310 & 4.25634792 & 137 \\
15 & 4.33769479 & 234 & $[16,22]$ & 4.26368640 & 4.25568680 & 234 \\
16 & 4.31356586 & 273 & $[16,22]$ & 4.25653677 & 4.25334937 & 273 \\
17 & 4.29729304 & 404 & $[17,22]$ & 4.25488172 & 4.25246032 & 404 \\
18 & 4.28454179 & 598 & $[18,25]$ & 4.25366607 & 4.25195768 & 598 \\
19 & 4.27534179 & 867 & $[19,25]$ & 4.25281325 & 4.25153731 & 867 \\
20 & 4.26865492 & 1,286 & $[20,27]$ & 4.25221088 & 4.25126858 & 1,286 \\
21 & 4.26369999 & 1,904 & $[21,27]$ & 4.25179712 & 4.25110183 & 1,904 \\
22 & 4.26011043 & 2,770 & $[22,29]$ & 4.25145172 & 4.25096163 & 2,770 \\
23 & 4.25748629 & 4,076 & $[23,30]$ & 4.25120915 & 4.25086921 & 4,076 \\
24 & 4.25557605 & 5,965 & $[24,32]$ & 4.25106732 & 4.25081528 & 5,965 \\
25 & 4.25421769 & 8,834 & $[25,33]$ & 4.25095420 & 4.25077015 & 8,832 \\
26 & 4.25322530 & 12,867 & $[26,34]$ & 4.25086824 & 4.25073894 & 12,867 \\
27 & 4.25250217 & 18,776 & $[27,35]$ & 4.25080988 & 4.25071905 & 18,776 \\
28 & 4.25198346 & 27,505 & $[28,36]$ & 4.25076945 & 4.25070476 & 27,505 \\
29 & 4.25161269 & 39,886 & $[29,37]$ & 4.25074166 & 4.25069499 & 39,885 \\
30 & 4.25134511 & 58,122 & $[30,37]$ & 4.25072122 & 4.25068820 & 58,121 \\
31 & 4.25115320 & 85,197 & $[31,39]$ & 4.25070715 & 4.25068356 & 85,195 \\
32 & 4.25101585 & 124,977 & $[32,40]$ & 4.25069709 & 4.25068039 & 124,975 \\
33 & 4.25091756 & 196,165 & $[33,41]$ & 4.25069155 & 4.25067838 & 196,152 \\
34 & 4.25084730 & 286,884 & $[34,42]$ & 4.25068598 & 4.25067676 & 286,867 \\
35 & 4.25079708 & 420,288 & $[35,43]$ & 4.25068208 & 4.25067563 & 420,256 \\
36 & 4.25076128 & 615,014 & $[36,44]$ & 4.25067935 & 4.25067486 & 614,953 \\
37 & 4.25073576 & 900,137 & $[37,45]$ & 4.25067748 & 4.25067433 & 900,039 \\
38 & 4.25071757 & 1,317,040 & $[38,46]$ & 4.25067615 & 4.25067395 & 1,316,926 \\
39 & 4.25070465 & 1,929,522 & $[39,49]$ & 4.25067524 & 4.25067369 & 1,929,306 \\
40 & 4.25069547 & 2,825,025 & $[40,50]$ & 4.25067460 & 4.25067352 & 2,824,696 \\
41 & 4.25068895 & 4,136,030 & $[41,54]$ & 4.25067415 & 4.25067339 & 4,135,406 \\
42 & 4.25068433 & 6,054,176 & $[42,55]$ & 4.25067384 & 4.25067331 & 6,053,091 \\
43 & 4.25068104 & 8,864,604 & $[43,62]$ & 4.25067362 & 4.25067325 & 8,863,146 \\
44 & 4.25067872 & 12,978,501 & $[44,57]$ & 4.25067347 & 4.25067321 & 12,975,903 \\
45 & 4.25067707 & 19,000,617 & $[45,58]$ & 4.25067336 & 4.25067318 & 18,997,105 \\
46 & 4.25067591 & 27,814,141 & $[46,65]$ & 4.25067329 & 4.25067316 & 27,808,370 \\
47 & 4.25067508 & 40,714,712 & $[47,66]$ & 4.25067323 & 4.25067314 & 40,706,538 \\
\hline
\end{tabular}
\caption{Numerical results of Algorithm~\ref{alg:SystematicConstruction}.
For each initial dimension $d$, we report the auxiliary objective value $A(d)$, the associated support size $K$, the range of movement lengths after taking the hitting closure, the rendezvous times $R_{\mathrm{cl}}(d)$ and $R_{\mathrm{heu}}(d)$, and the resulting support size $K'$.
All values were computed using exact arithmetic.
We retain eight decimal places, rounding $A(d)$ downwards and the rendezvous times upwards so as to obtain valid upper bounds.}
\label{tab:SystematicConstruction}
\end{table}

Interestingly, for every $16\leq d\leq47$, the hitting family we obtain satisfies $\ell_{\min}=d$ and $\ell_{\max}<3d/2$.
In particular, every family $S_d$ for these values of $d$ contains a movement compatible with $S_d$, while none of its movements needs to be extended by more than half its initial length.
In all our numerical experiments, reoptimizing the probability distribution improves the expected rendezvous time.
Moreover, although reoptimization may result in eliminating some of the movements, the resulting decrease in support size is always small.

\begin{figure}[p]
\centering
\includegraphics[width=\linewidth,height=0.82\textheight,
keepaspectratio]{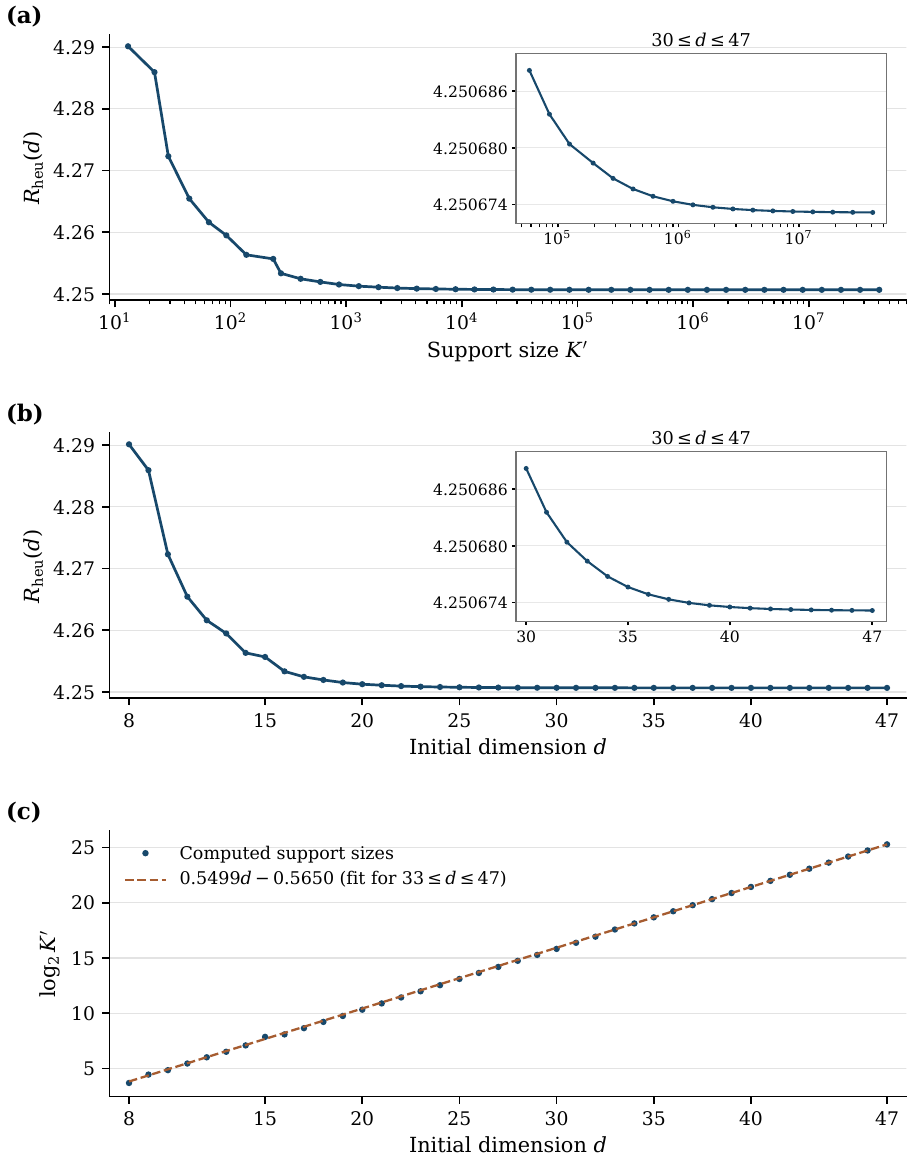}
\caption{A graphical representation of the numerical results
of Table~\ref{tab:SystematicConstruction}.
(a) depicts the rendezvous time as a function of the support
size $K'$.
(b) shows the rendezvous time as a function of the dimension $d$.
(c) shows $\log_2 K'$ as a function of $d$.
Remarkably, the latter is nearly linear in $d$ for all dimensions
considered. A linear fit for $33\leq d\leq47$ suggests that the
support size increases by a factor of approximately $1.464$
when the dimension increases by one.}
\label{fig:SystematicConstruction}
\end{figure}

Figure~\ref{fig:SystematicConstruction}(c) suggests that the support size grows exponentially in the initial dimension $d$, while the improvement in the expected rendezvous time becomes increasingly small.
For example, from $d=39$ to $d=47$, the support size increases by a factor of more than $21$, while the expected rendezvous time decreases by less than $6\cdot10^{-7}$.

We emphasize that the objective of our construction is to obtain small expected rendezvous times rather than to minimize the support size required to attain a prescribed rendezvous time.
For comparison, the construction of Han et al.~\cite{HanDuVeraZuluaga2008} establishes that $\mathcal R<4.2574$ using a distance-preserving family of movements of length $15$ consisting of $128$ antipodal pairs.

Finally, for $d=47$, the exact evaluation of the expected rendezvous time gives
$$
\mathcal R\leq R_{\mathrm{heu}}(47)
=\frac{32887989681675804482993871}{7737125064004196613509758}
<4.25067314,
$$
as promised at the beginning of the section.

For every value of $d$ considered in Table~\ref{tab:SystematicConstruction}, we provide the hitting family $\widehat S_d$, together with the rational probability distributions $\widehat p_d$ and $p'_d$ before and after reoptimization, respectively.
Recall that $S_d$ and $p_d$ can be recovered by considering the prefixes of length $d$ of the movements in $\widehat S_d$ and their corresponding probabilities in $\widehat p_d$.
We also provide the code used to verify the hitting property of each family and to compute all entries of Table~\ref{tab:SystematicConstruction} using exact arithmetic.
All these data and the corresponding verification code are available at the following link
\begin{center}
\small
\url{https://github.com/theory-computation/rendezvous-line-reviewer/tree/main/upper-bound/systematic-001}
\end{center}

\subsection{Further Improving the Upper Bound}
\label{sec:NewComputer-AssistedUpperBounds}

In this section we describe a recursive construction of hitting families and use it to establish that $\mathcal R<\ubcert$, proving Theorem~\ref{thm:upperbound}.
More specifically, our construction gives a hitting family $S$ and a rational reflection-invariant probability distribution $p$ over $S$ such that
$$
R_{\mathcal A(S,p)}=\ubexact<\ubcert.
$$
The family contains $\ubsupportsize$ movements (up to antipodes), whose lengths range from $\ubmovementlower$ to $\ubmovementupper$.

The main observation underlying our construction is that different collections of movements may admit the same extensions.
Consider a family of movements $S_t=\{x^1,\ldots,x^k\}\subseteq\mathcal X_t$.
We associate with $S_t$ a graph in which two movements are adjacent if they are incompatible.
Thus, the movements belonging to each connected component of the graph can be extended independently of the movements in the remaining components.

For every ordered pair of movements $(x^i,x^j)$ for which $T(x^i,x^j)=+\infty$, we record the value
$$
g_{ij}=1+\frac{D^{x^j}(t)-D^{x^i}(t)}{2},
$$
and set $g_{ij}=0$ whenever $T(x^i,x^j)$ is finite.
Extending $x^i$ and $x^j$ by one move $\sigma_i$ and $\sigma_j$, respectively, changes a positive entry $g_{ij}$ to
$$
g_{ij}+\frac{\sigma_j-\sigma_i}{2}.
$$
Consequently, two connected components admit the same extensions if the matrices $(g_{ij})$ indexed by their respective movements agree up to relabelling.
The same observation applies to transposed matrices, provided that the extensions are reflected.

By varying the families of initial movements, their probabilities and the rules determining their extensions, we obtain different distributions over the extensions of the same prefix.
Our next goal is to choose among these distributions so as to obtain hitting families with smaller expected rendezvous times.
For a prescribed value $r$, by Lemma~\ref{lem:rationalrend}, a hitting family $S$ and a reflection-invariant distribution $p$ over $S$ satisfy $R_{\mathcal A(S,p)}<r$ if and only if
$$
p^\top M^S p+r\|p\|_2^2<r.
$$
Once we fix the probabilities of sampling the prefixes, the contribution of each pair of prefixes to the above expression depends only on the distributions over their respective extensions.
Moreover, rendezvous times realized during the execution of the prefixes are independent of the choice of their extensions.
We use these observations to simultaneously choose among the extensions of different prefixes, subject to the hitting property, and subsequently reoptimize the probabilities of the prefixes.

Similarly to Section~\ref{sec:ChoosingMovements}, we also use the expected rendezvous time of a new movement against the current probability distribution to identify additional movements.
Unlike the construction of Section~\ref{sec:ChoosingMovements}, here we require that the additional movements, together with their antipodes, be compatible with every movement in the current hitting family.
Among these additional movements, we select a mutually compatible collection and reoptimize the probability distribution over the resulting family.

Using this approach, we obtained a construction with $1{,}623{,}843$ initial movements starting with $+1$, of which $2{,}928$ are not extended further, while the remaining movements have length $38$.
To each initial movement we assign a positive integer, and sample a movement with probability proportional to its associated integer.
For every movement to be extended, the construction specifies a rule, the movement's index within the rule, and whether the extensions prescribed by the rule are reflected.
For every possible extension by one move, the rule specifies its probability, the rule and index corresponding to the extended movement, and whether its subsequent extensions are reflected.
All probabilities associated with these extensions are rational.

We apply these rules recursively. 
Whenever an extended movement is assigned to a singleton component, it is not extended further.
For movements that reach length $108$ without terminating, we compute their remaining extensions using a greedy construction similar to that of Section~\ref{sec:HittingClosure}.
Finally, each agent independently reflects her sampled movement with probability $1/2$.
Since all the choices of an agent, including the decision to terminate a movement, depend only on her own samples, each agent can sample her entire movement before the beginning of an epoch.

A similar construction gives a considerably smaller hitting family $S'$, together with a rational reflection-invariant probability distribution $p'$ over $S'$, such that
$$
R_{\mathcal A(S',p')}<\ubsimple.
$$
The family contains $\ubsupportsizesimple$ movements (up to antipodes), whose lengths range from $\ubmovementlowersimple$ to $\ubmovementuppersimple$.
In particular, both constructions establish that $\mathcal R<\ub$.

For the second construction, we start with $760{,}002$ movements whose first move is $+1$, of which $623$ are not extended further, while the remaining movements have length $36$.
In this case, the length at which we stop applying the recursive extensions and compute the hitting closure varies from $36$ to $55$.
Moreover, the probabilities of the extensions may depend on the number of moves remaining before we compute the hitting closure.

Both results were verified independently of the search.
For every pair of movements that have not yet resulted in rendezvous, we use their prescribed extensions to update the corresponding entry $g_{ij}$.
When comparing movements assigned to different rules, or movements that are not extended recursively, we use their respective prescribed extensions.
In particular, we verify that every pair of distinct movements of positive probability results in rendezvous no later than the end of the shorter movement.
We also verify that distinct sequences of choices of positive probability give distinct movements, allowing us to count the movements in the resulting families.

Let $D$ be a common denominator of the probabilities in $p$.
Since the entries of $M^S$ are integers, the quantities $D^2p^\top M^S p$ and $D^2\|p\|_2^2$ are integers.
To compute these quantities without explicitly enumerating the movements, we aggregate the products of their probabilities over pairs of prefixes that have the same distance, the same prescribed extensions and the same remaining number of recursive extensions.
In doing so, we distinguish pairs of identical prefixes from pairs of different prefixes.
We account for the actual time at which rendezvous occurs, or at which identical movements terminate.
Using exact arithmetic, we compute the above integers and evaluate the expression of Lemma~\ref{lem:rationalrend}.
We proceed analogously for $S'$ and $p'$.

The initial movements, the rules determining their extensions and the corresponding rational probabilities, together with the code used to verify the hitting property and evaluate the expected rendezvous times using exact arithmetic, are available at the following link
\begin{center}
\small
\url{https://github.com/theory-computation/rendezvous-line-reviewer/tree/main/upper-bound/recursive-hitting-002}
\end{center}

%=====================================================
%=====================================================
%=====================================================
%=====================================================
\section{Lower-Bounds Machinery}
\label{sec:Lower-Bounds Machinery}
%=====================================================
%=====================================================
%=====================================================
%=====================================================

In this section we prove the following lower bound on the symmetric rendezvous value.
\begin{theorem}
\label{thm:lowerbound}
The symmetric rendezvous value satisfies
$$
\mathcal R>\lbnewfrac=\lbnewexact.
$$
\end{theorem}
In particular, Theorem~\ref{thm:lowerbound} refutes the conjecture of Han et al.~\cite{HanDuVeraZuluaga2008} that $\mathcal R=4.25$.

%------------------------------------------------------------------------------------------
\subsection{The \texorpdfstring{$(T,k)$}{(T,k)}-Revelation Rendezvous Problem}
\label{sec:LowerBoundsTheoryHere}
%------------------------------------------------------------------------------------------
In this section, we develop the lower-bound relaxation described in Section~\ref{sec:ResultsMadeFormal}. 
Our starting point is the common-orientation problem considered by Han et al.~\cite{HanDuVeraZuluaga2008}, together with the use of revealed information for obtaining lower bounds introduced by Alpern~\cite{Alpern2007RevealedInformation}. 
Our contribution is a new hierarchy of relaxations, parameterized by two integers $T$ and $k$. The agents first execute $T$ moves, and if they have not met and their movements differ, they continue for another $k$ moves before their locations are revealed. If their first $T$ moves are identical, they instead start again with new movements.
This allows us to obtain significantly stronger lower bounds. 
Moreover, the formulation provides a hierarchy of finite optimization problems, allowing us to investigate stronger lower bounds by considering different values of $T$ and $k$.

For fixed integers $T\geq1$ and $k\geq0$, we define an auxiliary version of the symmetric rendezvous problem, which we call the \emph{$(T,k)$-Revelation Rendezvous Problem}. The problem is defined on the integer lattice. Two agents start at distance $2$, without loss of generality at positions $-1$ and $1$, and have a common orientation of the line. They do not know which agent is initially on the left and which is initially on the right.
At every integer time step, each agent must move exactly one unit to one of the two neighboring lattice points; staying put is not allowed. Thus, a movement of length $T+k$ is an element of $\mathcal X_{T+k}$.
A feasible solution is a probability distribution $p$ over $\mathcal X_{T+k}$. Both agents use the same distribution $p$, and their samples are independent. In contrast to the original rendezvous problem, $p$ is not required to be invariant under reflection, since the agents now have a common orientation. 
%Therefore, we do not require $p_x=p_{-x}.$

Given a feasible distribution $p$, we define a randomized process for the two agents. After we present the process, we quantify its performance on input $p$. 
At time $0$, the first epoch begins. At the beginning of every epoch, including the first one, each agent independently samples a movement from $p$. Time within an epoch is measured from the beginning of that epoch.
\begin{algorithm}[H]
\caption{$(T,k)$-Revelation strategy induced by $p$}
\label{alg:revelation}
\textbf{Input:} A distribution $p$ over $\mathcal X_{T+k}$.

At the beginning of each epoch, both agents independently
sample movements from $p$.
\begin{enumerate}[(i)]
\item Execute the first $T$ moves, stopping if rendezvous occurs.

\item Otherwise, reveal whether the first $T$ moves are identical. If so,
discard the sampled movements and begin a new epoch
(the agents are again at distance $2$).

\item Otherwise, execute the remaining $k$ moves,
stopping if rendezvous occurs. If not, reveal both
locations and rendezvous directly in an additional
$d/2$ time units, where $d$ is their distance at time $T+k$.
\end{enumerate}
\end{algorithm}

Thus, an epoch begins when the two agents independently sample movements from $p$. It terminates either when rendezvous occurs, or at time $T$ if the first $T$ moves of the two sampled movements are identical. In the latter case the agents have made identical displacements and are therefore again at distance $2$. In that case, their sampled movements are discarded and a new epoch begins with fresh independent samples from $p$.
If, on the other hand, the first $T$ moves are different and rendezvous has not yet occurred, the agents continue with the remaining $k$ moves of their sampled movements. If they still fail to rendezvous, their positions are revealed at time $T+k$ and rendezvous is completed directly.
We note that when the first $T$ moves are identical, Han et al.~\cite{HanDuVeraZuluaga2008} have the agents adopt an optimal mixed strategy on the directed line.
Our change concerns the case that the first $T$ moves are different and rendezvous has not occurred, in which case we allow another $k$ moves before revealing the locations.

We now quantify the performance of the process induced by $p$. The total rendezvous time includes the time spent in every epoch, including epochs that terminate with resampling at time $T$. For a probability distribution $p$ over $\mathcal X_{T+k}$, let
$
F_{T,k}(p)
$
denote the expected total rendezvous time of the above process, allowing the value $+\infty$. We define
$$
\mathcal S_{T,k}
=
\inf_p F_{T,k}(p),
$$
where the infimum is taken over all probability distributions on $\mathcal X_{T+k}$.

The \texorpdfstring{$(T,k)$}{(T,k)}-Revelation Rendezvous Problem differs from the original symmetric rendezvous problem in two respects. First, the agents have a common orientation, and therefore the distribution $p$ is not required to be invariant under reflection. 
Second, if rendezvous has not occurred by time $T$, the agents are informed whether their first $T$ moves are identical.
If they are different, the agents execute up to $k$ additional moves before their locations are revealed and rendezvous is completed directly.
 The resampling rule for identical first-$T$ movements is imposed as part of the definition of the auxiliary problem. Showing that its optimal value is nevertheless a lower bound on $\mathcal R$ requires a separate argument, and we do that next. 

\begin{lemma}
\label{lem:revelationlowerbound}
For every $T\geq1$ and $k\geq0$, we have
$
\mathcal R\geq\mathcal S_{T,k}.
$
\end{lemma}

\begin{proof}
By Lemma~\ref{lem:gridreduction}, in the definition of $\mathcal R$ it is sufficient to consider distributions over infinite binary movements in $\{-1,+1\}^{\mathbb N}$. We further relax the original rendezvous problem by giving the agents a common orientation of the line, or equivalently by dropping the requirement that the distribution of a movement is invariant under reflection. We call this \emph{the Common Orientation Rendezvous Problem}. Let $\mathcal R_{\mathrm c}$ denote the infimum expected rendezvous time in this relaxed problem. Since every feasible strategy for the original problem is also feasible for the common-orientation problem,
we have 
$
\mathcal R\geq \mathcal R_{\mathrm c}.
$
Hence, it remains to prove that
$
\mathcal R_{\mathrm c}\geq \mathcal S_{T,k}.
$

For fixed $0<\varepsilon<T$, let $\mathcal D$ be a feasible strategy for the common-orientation rendezvous problem such that
$
R_{\mathcal D}<\mathcal R_{\mathrm c}+\varepsilon.
$
Let $p$ be the distribution induced by the first $T+k$ moves sampled from $\mathcal D$, let $s$ denote the probability that two independent samples from $p$ have identical first $T$ moves, and let $C$ denote the expected duration of the first epoch of Algorithm~\ref{alg:revelation}.
We couple the two strategies using the same sampled movements during the first epoch.

Suppose first that the two agents execute the same first $T$ moves, say $z\in\mathcal X_T$.
Conditional on both agents having sampled $z$, their remaining movements are independent samples from the same conditional distribution.
Since the agents are still at distance $2$ and have a common orientation, their expected remaining rendezvous time under $\mathcal D$ is at least $\mathcal R_{\mathrm c}$.

Otherwise, both strategies agree until time $T+k$ or until rendezvous occurs.
If the agents are still at distance $d$ at time $T+k$, any continuation requires at least $d/2$ additional time.

Combining the two cases, we obtain
$$
C+s\mathcal R_{\mathrm c}
\leq R_{\mathcal D}
<\mathcal R_{\mathrm c}+\varepsilon.
$$
Since every epoch ending with resampling lasts exactly $T$ time units, we have $C\geq sT$, and therefore
$$
s<\frac{\mathcal R_{\mathrm c}+\varepsilon}{T+\mathcal R_{\mathrm c}}<1.
$$
Since the duration of each epoch is bounded and resampling initiates an independent epoch, we obtain
$$
\mathcal S_{T,k}
\leq\frac{C}{1-s}
\leq\mathcal R_{\mathrm c}+\frac{\varepsilon}{1-s}
\leq\mathcal R_{\mathrm c}
+\frac{\varepsilon(T+\mathcal R_{\mathrm c})}{T-\varepsilon}.
$$
Since $\varepsilon$ was arbitrary, the lemma follows.
\end{proof}

Our next goal is to express $\mathcal S_{T,k}$ as the minimum of a finite nonlinear optimization problem. For convenience, we enumerate all movements in $\mathcal X_{T+k}$ as 
$
\{x^1,\ldots,x^n\},
$
where
$n=|\mathcal X_{T+k}|=2^{T+k}$. 
For the calculations, we place the agent following $x^i$ at $-1$ and the agent following $x^j$ at $1$. Their positions at integer time $t$ are
$
-1+D^i(t)
,
1+D^j(t),
$
respectively. We define
$$
\tau_{ij}
=
\min\left\{
t\in\{1,\ldots,T+k\}:
D^i(t)-D^j(t)=2
\right\},
$$
with $\tau_{ij}=+\infty$ when the set is empty.

Next we encode the resampling using matrix $E_{T,k}$ defined as
$$
(E_{T,k})_{ij}
=
\begin{cases}
1,
&(x^i_1,\ldots,x^i_T)=(x^j_1,\ldots,x^j_T),\\
0,
&\text{otherwise}.
\end{cases}
$$
Let $c_{ij}$ be the duration of the first epoch conditional on the ordered pair of sampled movements being $(x^i,x^j)$, that is
$$
c_{ij}
=
\begin{cases}
T,
&(E_{T,k})_{ij}=1,\\[1mm]
\tau_{ij},
&(E_{T,k})_{ij}=0,\quad \tau_{ij}<+\infty,\\[1mm]
T+k+\dfrac{|2+D^j(T+k)-D^i(T+k)|}{2},
&(E_{T,k})_{ij}=0,\quad \tau_{ij}=+\infty.
\end{cases}
$$
The second case includes rendezvous both during the first $T$ moves and during the additional $k$ moves. In the third case, the additional moves determine the distance remaining at revelation. In the first case, those additional moves are discarded and do not contribute to the cost.

We define the symmetric epoch-cost matrix $Q_{T,k}$ and the epoch-meeting matrix $B_{T,k}$ by
$
(Q_{T,k})_{ij}=\frac{c_{ij}+c_{ji}}2,
$
and 
$
B_{T,k}=\mathbf1\mathbf1^\top-E_{T,k}.
$
In particular,
$
(Q_{T,k})_{ij}=T
$
whenever 
$(E_{T,k})_{ij}=1$.
This applies to all pairs having identical first $T$ moves (among the $T+k$ moves in total) and not only to diagonal entries.
Note that both matrices $Q_{T,k},E_{T,k}$ have dimension $2^{T+k}\times2^{T+k}$. The meaning of these matrices is clarified in the next lemma, which is proved in Appendix~\ref{app:revelationvalue}.

\begin{lemma}
\label{lem:revelationvalue}
For every $T\geq1$ and $k\geq0$, the value $\mathcal S_{T,k}$ is the minimum of

\begin{equation*}
\begin{aligned}
\text{minimize}\qquad
& \frac{p^\top Q_{T,k}p}{1- p^\top E_{T,k}p}
\\
\text{subject to}\qquad
& p\in\Delta_n
\end{aligned}
\tag{$\nlp{T}{k}$}
\label{nlp:Tk}
\end{equation*}
The minimum is attained, and every minimizing probability vector is an optimal distribution for the $(T,k)$-revelation rendezvous problem.
\end{lemma}

For $k=0$, our fractional program reduces to the finite-horizon lower-bound formulation of Han et al.~\cite{HanDuVeraZuluaga2008}. 
For fixed $T\geq1$, we also have
$$
\mathcal S_{T,k}\leq\mathcal S_{T,k+1},
$$
for every $k\geq0$.
Indeed, given a distribution $p$ over $\mathcal X_{T+k+1}$, let $p'$ be the distribution induced by its prefixes of length $T+k$.
Resampling occurs with the same probability under both distributions, and postponing revelation cannot decrease the duration of an epoch that ends with rendezvous.
Hence, $F_{T,k}(p')\leq F_{T,k+1}(p)$, and the inequality follows by taking infima. 
To obtain certified lower bounds, we follow the semidefinite weak-duality approach of Han et al. We use a sufficient certificate in which the relevant matrix is expressed as the sum of a positive semidefinite matrix and an entrywise nonnegative matrix.

By Lemmata~\ref{lem:revelationlowerbound} and~\ref{lem:revelationvalue},
any lower bound on the value of $\nlp{T}{k}$ is also a lower bound
on $\mathcal R$, for every $T\geq1$ and $k\geq0$.
Hence, we need not solve~\eqref{nlp:Tk} to optimality, a task complicated by the fact that the objective function is in general non-convex.
Following the work of Han et al.~\cite{HanDuVeraZuluaga2008}, we establish the following sufficient condition using weak duality.
We give its proof in Appendix~\ref{app:sdpcertificate}.

\begin{lemma}
\label{lem:revelationcertificate}
Fix $T\geq1$, $k\geq0$, and $f\in\mathbb R$, and let $n=2^{T+k}$.
Suppose there exist matrices $P,N\in\mathbb R^{n\times n}$ satisfying conditions
\begin{equation}
\label{eq:dual-certificate}
Q_{T,k}-fB_{T,k}=P+N,~~P\succeq0,~~N\geq \bzero.
\end{equation}
Then, no feasible solution to~\eqref{nlp:Tk} has value less than $f$.
\end{lemma}

The methodology then for establishing lower bounds to $\mathcal R$ follows immediately, and is summarized for convenience in the next corollary. 

\begin{corollary}
\label{cor: lower bound certificate}
Fix $T\geq1$, $k\geq0$, and $f\in\mathbb R$, and let $n=2^{T+k}$. 
If there are matrices $P,N\in\mathbb R^{n\times n}$ satisfying conditions~\eqref{eq:dual-certificate}, then $\mathcal R \geq f$. 
\end{corollary}

\begin{proof}
By Lemma~\ref{lem:revelationlowerbound}, we have $\mathcal R \geq \mathcal S_{T,k}$.
By Lemma~\ref{lem:revelationvalue}, $\mathcal S_{T,k}$ can be computed as the optimal value to $\nlp{T}{k}$, while by Lemma~\ref{lem:revelationcertificate} that value is at least $f$, and the claim follows.
\end{proof}

%------------------------------------------------------------------------------------------
\subsection{New Computer-Assisted Lower Bounds - Proof of Theorem~\ref{thm:lowerbound}}
\label{sec:NewComputer-AssistedLowerBounds}
%------------------------------------------------------------------------------------------

In this section we first establish that
\begin{align*}
\mathcal S_{\lbT,\lbK}&\geq\lbfrac=\lbexact,\\
\mathcal S_{\lbTnew,\lbKnew}&>\lbsignedfrac=\lbsignedexact.
\end{align*}
We then use the reflection invariance of feasible distributions for the original rendezvous problem, together with necessary conditions for their optimality, to establish the lower bound of Theorem~\ref{thm:lowerbound}.

\subsubsection{A Lower Bound for the \texorpdfstring{$(\lbT,\lbK)$}{(43,2)}-Revelation Problem}

For this section, we let $T=\lbT$, $k=\lbK$, $n=2^{T+k}$ and $f_0=\lbfrac$.
Using computer-assisted calculations, we obtained an integer matrix $Z$ with $n$ rows and $\lbcols$ columns such that, for $D=\lbD$,
\begin{equation}
\label{eq:integercertificate}
Q_{T,k}-f_0B_{T,k}-\frac{1}{D^2}ZZ^\top\geq\bzero.
\end{equation}
To see why this suffices, set
$$
P=\frac{1}{D^2}ZZ^\top,~~N=Q_{T,k}-f_0B_{T,k}-P.
$$
Then $P\succeq\bzero$ and, by~\eqref{eq:integercertificate}, $N\geq\bzero$.
Hence, the claimed lower bound on $\mathcal S_{T,k}$ follows from Lemmata~\ref{lem:revelationvalue} and~\ref{lem:revelationcertificate}.

We briefly explain how we verified the $2^{90}$ inequalities in~\eqref{eq:integercertificate}.
Recall that the rows of $Z$ are indexed by the movements in $\mathcal X_{T+k}$.
We partition these movements into $\lbprefixes$ families, each consisting of all movements having a prescribed prefix.
The lengths of these prefixes range from $8$ to $21$.
If two movements have the same prefix, the agents are again at distance $2$ after executing it.
If the prefixes are different, then, for one of the two initial placements of the agents, rendezvous occurs at the first move at which the prefixes differ.
For the other placement, we first compute the earliest possible rendezvous time given the two prefixes.
We then use the number of moves each agent makes away from the other after completing its prefix to improve this lower bound.

In Appendix~\ref{app:integercertificate} we describe how the prefix and the remaining moves determine each row of $Z$, and how we verified~\eqref{eq:integercertificate} using exact arithmetic, without explicitly constructing $Z$.
The prefixes and the integer data specifying the rows of $Z$, together with the code used to verify~\eqref{eq:integercertificate}, are available at the following link
\begin{center}
\small
\url{https://github.com/theory-computation/rendezvous-line-reviewer/tree/main/lower-bound/revelation-001}
\end{center}

\subsubsection{A Lower Bound for the \texorpdfstring{$(\lbTnew,\lbKnew)$}{(82,3)}-Revelation Problem}

We next establish that
$$
\mathcal S_{\lbTnew,\lbKnew}>\lbsignedfrac=\lbsignedexact.
$$

For this, we let $T=\lbTnew$, $k=\lbKnew$, $n=2^{T+k}$ and $f_1=\lbsignedfrac$.
For any distribution $p\in\Delta_n$, let $p'$ denote the distribution induced by the first $10$ moves.
In Appendix~\ref{app:recursivecertificate} we describe a recursive construction of a symmetric matrix $W_{10}$ of dimension $2^{10}\times 2^{10}$ such that
\begin{equation}
\label{eq:reducedrevelation}
p^\top\left(Q_{T,k}+\frac{17}{4}E_{T,k}\right)p
\geq (p')^\top W_{10}p'
\end{equation}
for every $p\in\Delta_n$.
Using computer-assisted calculations, we obtained a rational matrix $Z_{10}$ with $2^{10}$ rows and $1023$ columns such that
\begin{equation}
\label{eq:reducedcertificate}
W_{10}-f_1\bone\bone^\top-Z_{10}Z_{10}^\top
\geq\bzero.
\end{equation}
The latter inequality is verified using exact arithmetic in Appendix~\ref{app:recursivecertificate}.
Combining~\eqref{eq:reducedrevelation} and~\eqref{eq:reducedcertificate}, we obtain
$$
p^\top\left(Q_{T,k}+\frac{17}{4}E_{T,k}\right)p
\geq f_1.
$$
Let $s=p^\top E_{T,k}p$ be the probability that an epoch ends with resampling.
Since $s$ is the sum of the squares of the probabilities of the $2^T$ possible prefixes of length $T$, we have $s\geq 2^{-T}$.

If $s=1$, then $F_{T,k}(p)=+\infty$.
Otherwise, recalling that $f_1>17/4$, we obtain
\begin{align*}
F_{T,k}(p)
&=\frac{p^\top Q_{T,k}p}{1-s}\\
&\geq\frac{f_1-\frac{17}{4}s}{1-s}\\
&=f_1+\left(f_1-\frac{17}{4}\right)\frac{s}{1-s}\\
&\geq f_1+\frac{f_1-17/4}{2^T-1}.
\end{align*}
Since the latter bound holds for every feasible distribution, we conclude that
$$
\mathcal S_{T,k}\geq f_1+\frac{f_1-17/4}{2^T-1}>f_1,
$$
as desired.

\subsubsection{A Stronger Lower Bound for \texorpdfstring{$\mathcal R$}{R}}

We conclude this section by establishing that
$$
\mathcal R>\lbnewfrac=\lbnewexact,
$$
proving Theorem~\ref{thm:lowerbound}.
For this, we use the reflection invariance of feasible distributions, together with a necessary condition for optimality.

First we argue that there exists an optimal distribution for the symmetric rendezvous problem.
By Lemma~\ref{lem:gridreduction}, we may consider a sequence of reflection-invariant distributions over infinite binary movements whose expected rendezvous times converge to $\mathcal R$.
By passing to a subsequence, we may assume that the probabilities of all finite prefixes converge.
The limiting probabilities determine a reflection-invariant distribution $\mathcal D$.
For every positive integer $h$, the expected rendezvous time capped at $h$ depends only on the probabilities of the prefixes of length $h$.
Hence, this expectation under $\mathcal D$ is at most $\mathcal R$.
By letting $h$ tend to infinity, we obtain $R_{\mathcal D}=\mathcal R$.

For the rest of the proof, we assume that $\mathcal R\leq4.2506$, since otherwise the claimed bound holds.
Let $T=\lbTnew$, $k=\lbKnew$, and let $p$ be the distribution induced by the first $T+k$ moves of $\mathcal D$.
We use the notation of Appendix~\ref{app:recursivecertificate}, and recall from the proof of Lemma~\ref{lem:revelationlowerbound} that
$$
\mathcal R\geq p^\top Q_{T,k}p+
\mathcal R_{\mathrm c}p^\top E_{T,k}p.
$$
Moreover, by the previous section, we have
$\mathcal R_{\mathrm c}\geq\mathcal S_{T,k}>4.2504$.
Since $p^\top E_{T,k}p>0$, we obtain
\begin{equation}
\label{eq:strictphysicalcomparison}
\mathcal R>
p^\top\left(Q_{T,k}+\frac{17}{4}E_{T,k}\right)p.
\end{equation}

\paragraph{Using reflection invariance.}
For $m=10,15$, let
$$
\mathcal X_m^-=\{x\in\mathcal X_m:x_1=-1\}.
$$
For $x\in\mathcal X_m^-$, set
$q_m(x)=p_m(x)+p_m(-x)=2p_m(x)$.
For $m=10,15$, we define matrix $M_m$ indexed by movements in $\mathcal X_m^-$ by
$$
M_m(x,y)=\frac{W_m(x,y)+W_m(x,-y)}{2}.
$$
By the reflection invariance of $p_m$ and the simultaneous reflection invariance of $W_m$, we have
$$
p_m^\top W_m p_m=q_m^\top M_m q_m.
$$
Hence, by Appendix~\ref{app:recursivecertificate} and~\eqref{eq:strictphysicalcomparison}, we obtain
\begin{equation}
\label{eq:reflectedcomparison}
\mathcal R>q_m^\top M_m q_m.
\end{equation}

Using computer-assisted calculations, we obtained a rational matrix $G_{10}$ of dimension $512\times512$ such that, for $f_2=74774980001735/2^{44}$,
$$
M_{10}-f_2\bone\bone^\top-G_{10}G_{10}^\top
\geq\bzero.
$$
The inequality was verified using exact arithmetic.
In particular, we obtain
\begin{equation}
\label{eq:physicalgram}
\mathcal R\geq f_2+\|G_{10}^\top q_{10}\|_2^2.
\end{equation}

\paragraph{Restricting the support of an optimal distribution.}
Let $\mathcal P_0$ be the support of $q_{10}$.
We next identify a family of $68$ movements in $\mathcal X_{10}^-$ containing $\mathcal P_0$.
For $x\in\mathcal P_0$, let $\mathcal D_x$ be the distribution obtained by conditioning $\mathcal D$ on its first $10$ moves being either $x$ or $-x$.
For $x,y\in\mathcal P_0$, let $K_{xy}$ denote the expected rendezvous time when the two agents sample independently from $\mathcal D_x$ and $\mathcal D_y$, respectively.
Since these distributions are reflection-invariant, matrix $K$ is symmetric.
Moreover, all its entries are finite, since
$$
\sum_{x,y\in\mathcal P_0}q_{10}(x)q_{10}(y)K_{xy}
=\mathcal R
$$
and $q_{10}(x)>0$ for every $x\in\mathcal P_0$.

For every probability distribution $r$ over $\mathcal P_0$, the distribution
$
\sum_{x\in\mathcal P_0}r(x)\mathcal D_x
$
is feasible for the original rendezvous problem.
By the optimality of $\mathcal D$, the quadratic expression
$
\sum_{x,y\in\mathcal P_0}r(x)r(y)K_{xy}
$
is minimized for $r(x)=q_{10}(x)$, $x\in\mathcal P_0$.
Since $q_{10}(x)>0$ for every $x\in\mathcal P_0$, all partial derivatives of the above expression must be equal at the minimum.
Since also $K$ is symmetric, the quantities $\sum_{y\in\mathcal P_0}K_{xy}q_{10}(y)$ are equal for all $x\in\mathcal P_0$.
Their weighted average equals $\mathcal R$, and therefore
$$
\sum_{y\in\mathcal P_0}K_{xy}q_{10}(y)=\mathcal R
$$
for every $x\in\mathcal P_0$.
Alpern et al.~\cite{AlpernDuHanLeone2026Rendezvous} also use such a necessary condition for optimality.

For every $x,y\in\mathcal X_{10}^-$, we define
$$
c_{xy}=
\frac{H(x,y)+H(x,-y)}{2}
+
\begin{cases}
(4.2504-1)/2,&x=y,\\
0,&x\neq y.
\end{cases}
$$
We claim that $K_{xy}\geq c_{xy}$ for every $x,y\in\mathcal P_0$.
Indeed, the first term in the definition of $c_{xy}$ is the average of the four earliest possible rendezvous times given the first $10$ moves of the agents.
If $x=y$, then with probability $1/2$ the agents execute identical first $10$ moves.
The agents are then still at distance $2$.
For each $z\in\{x,-x\}$, conditional on both agents having executed $z$, their remaining movements are independent samples from the same conditional distribution.
Hence, in either case, their expected remaining rendezvous time is at least $\mathcal R_{\mathrm c}>4.2504$, whereas $H(x,x)=11$ accounts for only one additional time unit.
This proves the claim.

Consequently, for every $x\in\mathcal P_0$, we have
\begin{equation}
\label{eq:optimalprefix}
\sum_{y\in\mathcal X_{10}^-}c_{xy}q_{10}(y)\leq\mathcal R.
\end{equation}
Moreover, for every $v\in\mathbb R^{512}$, we have
$
\|G_{10}^\top q_{10}\|_2^2
\geq 2q_{10}^\top G_{10}v-\|v\|_2^2.
$
Combining~\eqref{eq:physicalgram} and~\eqref{eq:optimalprefix},
for every $x\in\mathcal P_0$ and every $\alpha\geq0$, we obtain
\begin{align}
(1+\alpha)\mathcal R
&\geq f_2-\|v\|_2^2+
\sum_{y\in\mathcal X_{10}^-}
q_{10}(y)\bigl(2(G_{10}v)_y+\alpha c_{xy}\bigr)
\nonumber\\
&\geq f_2-\|v\|_2^2+
\min_{y\in\mathcal X_{10}^-}
\bigl(2(G_{10}v)_y+\alpha c_{xy}\bigr).
\label{eq:prefixexclusion}
\end{align}

For every $x\in\mathcal X_{10}^-$, we obtained a non-negative rational number $\alpha_x$ and a rational vector $v_x$.
Using exact arithmetic, we verified that for $444$ of these movements
$$
f_2-\|v_x\|_2^2+
\min_{y\in\mathcal X_{10}^-}
\bigl(2(G_{10}v_x)_y+\alpha_x c_{xy}\bigr)
>(1+\alpha_x)4.2506.
$$
Since $\mathcal R\leq4.2506$, none of these movements can belong to $\mathcal P_0$, by~\eqref{eq:prefixexclusion}.
Let $\mathcal P$ denote the family of the remaining $68$ movements.

\paragraph{Establishing the lower bound.}
Let $\mathcal P'$ be the family of all movements of length $15$ having a prefix in $\mathcal P$, that is,
$$
\mathcal P'=\{xy:x\in\mathcal P,~y\in\mathcal X_5\}.
$$
In particular, the support of $q_{15}$ is contained in $\mathcal P'$ and $|\mathcal P'|=68\cdot2^5=2176$.
Let $M'_{15}$ be the submatrix of $M_{15}$ indexed by $\mathcal P'$.

Using computer-assisted calculations, we obtained a rational matrix $G_{15}$ of dimension $2176\times2176$ such that
$$
M'_{15}-\lbnewfrac\bone\bone^\top-G_{15}G_{15}^\top
\geq\bzero.
$$
We verified the inequality using exact arithmetic over all pairs of movements in $\mathcal P'$.
The claimed lower bound now follows from~\eqref{eq:reflectedcomparison}, completing the proof of Theorem~\ref{thm:lowerbound}.
We provide the integer data specifying matrices $V^+,V^-,Z^+,Z^-,G_{10},G_{15}$, the numbers $\lambda_0,\ldots,\lambda_{74}$ and the pairs $(\alpha_x,v_x)$ for all $x\in\mathcal X_{10}^-$.
We also provide two independent programs that verify the matrix inequalities using exact arithmetic, apply the test derived from~\eqref{eq:prefixexclusion} and construct $\mathcal P'$.
The data and the code are available at the following link
\begin{center}
\small
\url{https://github.com/theory-computation/rendezvous-line-reviewer/tree/main/lower-bound/revelation-002}
\end{center}

%=====================================================
%=====================================================
%=====================================================
%=====================================================
\section{Uniform Hitting Algorithms Give Optimal Rendezvous}
\label{sec:UniformDistributionsSuffice}
%=====================================================
%=====================================================
%=====================================================
%=====================================================
In this section we prove Theorem~\ref{thm:uniformdistributions} and establish the first part of the conjecture of Han et al.~\cite{HanDuVeraZuluaga2008} in a stronger form.
More precisely, we show that for every $\varepsilon>0$,
there exist an integer $\ell\geq1$ and a finite hitting family
$S\subseteq\mathcal X_\ell$ such that, for the uniform
distribution $u=\tfrac{1}{|S|}\bone$ over $S$,
$$
\mathcal R\leq R_{\mathcal A(S,u)}<\mathcal R+\varepsilon.
$$
We prove this in two steps.
First, in Section~\ref{sec:HittingAlgorithmsAreOptimal} we prove the following lemma.
\begin{lemma}
\label{lem:hittingfamiliessuffice}
For every $\varepsilon>0$, there exist an integer $\ell\geq1$, a
finite hitting family $S\subseteq\mathcal X_\ell$, and a
reflection-invariant distribution $p$ over $S$ such that
$
R_{\mathcal A(S,p)}<\mathcal R+\varepsilon.
$
\end{lemma}
That is, the restricted family of strategies we considered in Section~\ref{sec:UpperBoundsTheoryHere} suffices to approach $\mathcal R$ arbitrarily closely.
Then we show that the probabilities of any hitting algorithm can be replaced by uniform probabilities over a different hitting family of distinct movements, with an arbitrarily small increase in expected rendezvous time.
This is formalized by the following statement, which is proved in Section~\ref{sec:UniformHittingAlgorithms}.
\begin{lemma}
\label{lem:uniformhittingfamilies}
Let $S$ be a hitting family and let $p$ be a reflection-invariant
probability distribution over $S$. For every $\varepsilon>0$, there
exist an integer $L\geq1$ and a finite hitting family
$U\subseteq\mathcal X_L$ such that, for the uniform distribution
$u=\bone/|U|$, we have
$
R_{\mathcal A(U,u)}<R_{\mathcal A(S,p)}+\varepsilon.
$
\end{lemma}

In particular, consider the hitting family $S$ and rational distribution $p$ used to establish Theorem~\ref{thm:upperbound}. 
The construction in the proof of Lemma~\ref{lem:uniformhittingfamilies} gives a sequence of finite hitting families $U_k$, consisting of distinct movements of equal length, such that, for the uniform distribution $u_k$ over $U_k$, we have
$
\lim_{k\to\infty}R_{\mathcal A(U_k,u_k)}
=R_{\mathcal A(S,p)}
=\ubexact.
$
Thus, our improved upper bound can also be approached arbitrarily closely using uniform hitting algorithms.

We are now ready to prove Theorem~\ref{thm:uniformdistributions}. For fixed $\varepsilon>0$, and 
by Lemma~\ref{lem:hittingfamiliessuffice},
we can choose $S,p$ with
$R_{\mathcal A(S,p)}<\mathcal R+\varepsilon/2$.
By Lemma~\ref{lem:uniformhittingfamilies}, there is a hitting family
$U$ of distinct equal-length movements whose uniform distribution $u$ satisfies $R_{\mathcal A(U,u)}
<R_{\mathcal A(S,p)}+\varepsilon/2$. 
Overall, combining the two inequalities, we conclude that for every $\varepsilon>0$, there exists a hitting family $U$ such that, for the uniform distribution $u$ over $U$, we have
$
\mathcal R\leq R_{\mathcal A(U,u)}
%<R_{\mathcal A(S,p)}+\varepsilon/2
<\mathcal R+\varepsilon,
$
as wanted. 
To establish the convergence conjectured by Han et al.~\cite{HanDuVeraZuluaga2008}, it remains to show that the approximation can be achieved for every sufficiently large movement length.
Indeed, for a hitting family $U\subseteq\mathcal X_L$ and $n=mL+r$, with $m\geq1$ and $0\leq r<L$, concatenate $m$ movements from $U$ in all possible ways and append $r$ copies of the first move of each concatenation.
The resulting movements form a hitting family of size $|U|^m$. This is because any two distinct movements result in rendezvous during the first block in which they differ.
Sampling uniformly from this family amounts to sampling $m$ movements independently and uniformly from $U$.
The additional $r$ moves are executed only if all $m$ pairs of sampled movements coincide, and this event has probability $|U|^{-m}$.
Hence, the expected rendezvous time increases by
$
r/(|U|^m-1),
$
which tends to zero as $n$ tends to infinity.

%------------------------------------------------------------------------------------------
\subsection{Hitting Algorithms Give Optimal Rendezvous - Proof of Lemma~\ref{lem:hittingfamiliessuffice}}
\label{sec:HittingAlgorithmsAreOptimal}
%------------------------------------------------------------------------------------------
In this section we prove Lemma~\ref{lem:hittingfamiliessuffice}.
Fix $\varepsilon>0$. 
By Lemma~\ref{lem:gridreduction}, there is a feasible distribution
$\mathcal D$ over infinite binary ($\pm1$) movements such that
$
R_{\mathcal D}<\mathcal R+\frac{\varepsilon}{2}
$, where $\mathcal R$ is bounded. 
The argument we use is as follows. For each $d\geq 1$, we define a hitting family $S_d \subseteq \mathcal X_{5d}$, and a distribution $p_d$ over $S_d$, with the property that 
$$
\lim_{d\to\infty}R_{\mathcal A(S_d,p_d)}
=R_{\mathcal D}
$$
implying that for large enough $d$, we have 
$
R_{\mathcal A(S_d,p_d)}<\mathcal R+\varepsilon
$, 
as wanted.

First, we introduce some notation. For integer $d\geq1$, and 
$x=(x_1,\ldots,x_d)\in\mathcal X_d$, we set
$
\overleftarrow{x}=(-x_d,\ldots,-x_1).
$
Thus, after executing $x$, following $\overleftarrow{x}$ reverses
the path followed by $x$ and returns the agent to its starting point.
Set
$
a=(1,-1,-1)
$
and define
$
c(x)=(x_1a)(x_2a)\cdots(x_da),
$
where $x_i a$ is the three-step movement obtained by multiplying every
entry of $a$ by $x_i$, and therefore $c(x) \in \mathcal X_{3d}$. 
Finally, define
$$
y(x)=x\,\overleftarrow{x}\,c(x),
$$
that is $y(x)$ is the concatenation of movements $x, \overleftarrow{x}, c(x)$, which are performed in the displayed order, and so $y(x) \in \mathcal X_{5d}$.
In particular, note that an agent executing movement $y(x)$ is back at her starting position at time $2d$. 

Now we are ready to define $S_d \subseteq \mathcal X_{5d}$ and distribution $p_d$ over $S_d$. 
Distribution $\mathcal D$ defines a natural distribution over $\mathcal X_d$, where $x\in \mathcal X_d$ is assigned probability $p(x)$ that equals the probability that a random sample from $\mathcal D$ agrees with $x$ in its first $d$ moves. So, we define 
$$
S_d =\{
y(x): ~
x \in \mathcal X_d ~\&~ p(x)>0
\}
$$
and we set $p_d(y(x))=p(x)$, for every $y(x)\in S_d$.

\begin{claim}
$S_d$ is a hitting family. 
\end{claim}
\begin{proof}
We observe that different $x$ give different $y(x)$, and $y(-x)=-y(x)$.
Also, since $\mathcal D$ is reflection-invariant, $S_d$ is closed under antipodes and $p_d$ is also reflection-invariant.

Consider now distinct $y(x),y(x')\in S_d$. 
If the agents have not met by time $2d$, they are at their original positions and begin executing $c(x)$ and $c(x')$. 
Let $j\leq d$ be the first index for which $x_j\neq x'_j$.
The preceding three-step movements are identical, so the agents remain at distance $2$ until the $j$-th such movement. 
They then execute $a$ and $-a$ in some order. 
Since $T(a,-a)=1$ and $T(-a,a)=3$, they rendezvous by time $2d+3j\leq5d$, that is $S_d$ is a hitting family. 
\end{proof}

Thus, $(S_d,p_d)$ is a valid input to the hitting algorithm $\mathcal A(S_d,p_d)$ with performance $R_{\mathcal A(S_d,p_d)}$. 
Next we compare that to the performance $R_{\mathcal D}$ of $\mathcal D$. 

By Lemma~\ref{lem:rationalrend}, we have that 
$$
R_{\mathcal A(S_d,p_d)}
=
\frac{p_d^\top M^{S_d} p_d}
{1-\|p_d\|_2^2},
$$
where $M^{S_d}$ is the $|S_d|\times |S_d|$ hitting matrix of hitting family $S_d$, as per~\eqref{equa:hittingmatrix}. 
Note that $p_d^\top M^{S_d} p_d$ is the expected duration of one epoch of the constructed hitting algorithm $\mathcal A(S_d,p_d)$, and 
$\|p_d\|_2^2$ is the probability that the two agents choose the same movement \(y(x)\) (hence the same $x$), or in other words, the probability that the epoch fails to realize a rendezvous and the algorithm resamples.

Below we show 
in Claim~\ref{claim:limithitting} that $\lim_{d\to \infty} p_d^\top M^{S_d} p_d = R_{\mathcal D}$, and in Claim~\ref{claim:limitprob} that $\lim_{d\to \infty} \|p_d\|_2 = 0$. 
Together, the two claims show that 
$$
\lim_{d\to\infty} R_{\mathcal A(S_d,p_d)}
=
\lim_{d\to\infty}
\frac{p_d^\top M^{S_d} p_d}
{1-\|p_d\|_2^2}
=
\frac{\lim_{d\to\infty} p_d^\top M^{S_d} p_d}
{\lim_{d\to\infty}( 1-\|p_d\|_2^2)}
=
\lim_{d\to\infty} p_d^\top M^{S_d} p_d
= R_{\mathcal D},
$$
as wanted. 
In the proof of both claims below, we let $\tau$ denote the rendezvous time of two independent samples
from $\mathcal D$.%, and we also let $C_d=p_d^\top M^{S_d}p_d$ denote the expected duration of one epoch of $\mathcal A(S_d,p_d)$.

\begin{claim}
\label{claim:limithitting}
$\lim_{d\to \infty} p_d^\top M^{S_d} p_d = R_{\mathcal D}$.
\end{claim}
\begin{proof}
We observe that the two algorithms execute the same movements
during the first $d$ time units. Therefore, if $\tau\leq d$,
the epoch ends at time $\tau$. Otherwise, the epoch lasts at
least $d$ and at most $5d$ time units. It follows that
\begin{align*}
\Ex_{\mathcal D}[\min\{\tau,d\}]
\leq & p_d^\top M^{S_d}p_d\\
\leq &
\Ex_{\mathcal D}[\tau\mid\tau\leq d]\Pr_{\mathcal D}(\tau\leq d)
+5d\Pr_{\mathcal D}(\tau>d)\\
= &
\Ex_{\mathcal D}[\min\{\tau,d\}]
+4d\Pr_{\mathcal D}(\tau>d).
\end{align*}
It follows that 
$
| p_d^\top M^{S_d}p_d - \Ex_{\mathcal D}[\min\{\tau,d\}] | \leq 4d\Pr_{\mathcal D}(\tau>d).
$
Next, using the fact that $\tau$ is nonnegative, we see that
$$
d\Pr(\tau>d)
\leq 
\Ex_{\mathcal D}[\tau\mid\tau>d]\Pr(\tau>d)
= 
\Ex_{\mathcal D}[\tau\mathbf 1_{\{\tau>d\}}]
$$
and the last expectation tends to $0$, as $d$ tends to $\infty$, since $\Ex_{\mathcal D}[\tau]$ is finite.
It follows that 
$$
\lim_{d\to \infty} p_d^\top M^{S_d}p_d 
=\lim_{d\to \infty}  \Ex_{\mathcal D}[\min\{\tau,d\}]
=\Ex_{\mathcal D}[\tau]=R_{\mathcal D},
$$
where the second-to-last equality again follows from the fact that $R_{\mathcal D}$ is finite.
\end{proof}

\begin{claim}
\label{claim:limitprob}
$\lim_{d\to \infty} \|p_d\|_2 = 0$.
\end{claim}
\begin{proof}
We lower bound the rendezvous time of the nearly optimal distribution of movements $\mathcal D$  as follows:
\begin{align*}
R_{\mathcal D}
=&
\Ex_{\mathcal D}[\tau]
=
\Ex_{\mathcal D}[\tau\mid \tau\le d]\Pr_{\mathcal D}(\tau\le d)
+
\Ex_{\mathcal D}[\tau\mid \tau>d]\Pr_{\mathcal D}(\tau>d) \\
\geq & \Ex_{\mathcal D}[\tau\mid \tau>d]\Pr_{\mathcal D}(\tau>d) \\
\geq & d \Pr_{\mathcal D}(\tau>d).
\end{align*}
By the definition of $p_d$, the probability that two independent samples from $\mathcal D$ agree on their first $d$ moves is $\|p_d\|_2^2$.
Since in this case rendezvous is not realized by time $d$, we have
$$
\Pr_{\mathcal D}(\tau>d)\geq\|p_d\|_2^2.
$$
Combining the above, we get
$
\|p_d\|_2^2\leq\frac{R_{\mathcal D}}{d},
$
and since $R_{\mathcal D}$ is finite, the claim follows.
\end{proof}

%------------------------------------------------------------------------------------------
\subsection{Uniform Hitting Algorithms - Proof of Lemma~\ref{lem:uniformhittingfamilies}}
\label{sec:UniformHittingAlgorithms}
%------------------------------------------------------------------------------------------
In this section we show that every hitting algorithm can be approximated arbitrarily closely by a uniform hitting algorithm on a different family of equal-length movements.
We may assume that the support of $p$ is $S=\{x^1,\ldots,x^m\}$, that is, all movements in $S$ are sampled with positive probability.
In addition, and without loss of generality, we assume that all probabilities in $p$ are rational. Indeed, since $S$ is finite, every reflection-invariant probability distribution on $S$ can be approximated arbitrarily closely by reflection-invariant rational distributions. Moreover, by Lemma~\ref{lem:rationalrend}, $R_{\mathcal A(S,p)}$ is continuous in $p$, since $1-\|p\|_2^2>0$. Hence, it is sufficient to prove the claim for rational probabilities. To that end, we fix $r\in\naturals$ such that $rp_i\in\integers$ for all $i=1,\ldots,m$.

For every $k\in\naturals$, we let $r_k=kr$. Next we construct the following family of movements (and we show that it is a hitting family):
$$
U_k=
\left\{
x^{i_1}x^{i_2}\cdots x^{i_{r_k}}:
\begin{array}{l}
i_j\in\{1,\ldots,m\},\\
|\{j:i_j=i\}|=r_kp_i,\quad i=1,\ldots,m
\end{array}
\right\},
$$
where $x^{i_1}x^{i_2}\cdots x^{i_{r_k}}$ denotes the
concatenation of the corresponding movements.
In other words, $U_k$ contains all movements obtained by concatenating $r_k$ many movements from $S$, in any order, with the requirement that each $x^i$ appears exactly $r_kp_i$ times.
It follows that every element of $U_k$ has length
$$
L_k=r_k\sum_{i=1}^m p_i|x^i|,
$$
so $U_k\subseteq\mathcal X_{L_k}$.
We next observe that $S$ is a hitting family, which may contain movements of different lengths. We claim that no movement in $S$ can be a prefix of another distinct movement in $S$. Indeed, by the definition of a hitting family, every two distinct movements must result in rendezvous no later than the end of the shorter movement. If one movement were a prefix of another, the agents would execute identical moves until the shorter movement terminates, and hence would not rendezvous by that time, a contradiction.

It follows that every movement in $U_k$ has a unique decomposition into movements from $S$. Consequently, distinct arrangements give distinct movements in $U_k$, and therefore
$$
m_k:=|U_k|=\frac{r_k!}{\prod_{i=1}^m(r_kp_i)!}.
$$

\begin{claim}
$U_k$ is a hitting family.
\end{claim}
\begin{proof}
Since $S$ is closed under antipodes and $p$ is reflection-invariant, it follows that $U_k$ is also closed under antipodes. 
Moreover, as shown above, every movement in $U_k$ has a unique decomposition into movements from $S$.

Now consider two distinct movements $x,y\in U_k$. Since their decompositions are unique, there must be a first position $j$ at which their movements differ. Until that position, the agents execute identical movements and remain at distance $2$. At position $j$, they execute two distinct movements from $S$, which, by the hitting property of $S$, result in rendezvous no later than the end of the shorter movement. Therefore, the two distinct movements in $U_k$ result in rendezvous, and hence $U_k$ is a hitting family.
\end{proof}

Next we compare the performance of $\mathcal A(U_k,u_k)$,
where $u_k$ is the uniform distribution over $U_k$,
with that of $\mathcal A(S,p)$.
By Lemma~\ref{lem:rationalrend}, we have
$$
R_{\mathcal A(S,p)}
=
\frac{p^\top M^S p}{1-\|p\|_2^2},
\qquad
R_{\mathcal A(U_k,u_k)}
=
\frac{u_k^\top M^{U_k} u_k}{1-\|u_k\|_2^2}.
$$
Since $u_k=\tfrac{1}{m_k} \bone $, we have 
$\lim_{k\to\infty}\|u_k\|_2^2 = \lim_{k\to\infty}\tfrac{1}{m_k}=0$, and therefore, the proof of  Lemma~\ref{lem:uniformhittingfamilies} follows if we show that 
\begin{equation}
\label{equa:targetlimit}
\lim_{k\to\infty} u_k^\top M^{U_k} u_k = \frac{p^\top M^S p}{1-\|p\|_2^2}.
\end{equation}

%----------------

Let $H_k$ denote the duration of one epoch of $\mathcal A(U_k,u_k)$.
By the definition of the hitting matrix, we have
$
\Ex_{u_k}[H_k]=u_k^\top M^{U_k}u_k.
$
Recall that every movement in $U_k$ is a concatenation of $r_k$ movements from $S$.
For every integer $1\leq h\leq r_k$, let $H_{k,h}$ denote the time spent executing the first $h$ movements from $S$, stopping earlier if rendezvous occurs.

Similarly, let $G_h$ denote the time spent in the first $h$ epochs of $\mathcal A(S,p)$, stopping earlier if rendezvous occurs.
Here, $\Ex_{u_k}$ denotes expectation when the agents independently sample from $u_k$, whereas $\Ex_p$ denotes expectation when they independently sample from $p$ at the beginning of each epoch.

The argument we use next is as follows. First, we show in Claim~\ref{claim:LimitOfHk,h} that for every fixed $h$, as $k$ tends to infinity,
$
\Ex_{u_k}[H_{k,h}]
$
tends to 
$
\Ex_p[G_h].
$
Then we show in Claim~\ref{claim:BoundedExpectedAdditionalTime} that the expected additional time $H_k-H_{k,h}$ can be made arbitrarily small by choosing $h$ sufficiently large and then letting $k$ tend to infinity.
Combining these two claims will give the limit~\eqref{equa:targetlimit}.

%------------
\begin{claim}
\label{claim:LimitOfHk,h}
For every fixed integer $h\geq1$,
$$
\lim_{k\to\infty}\Ex_{u_k}[H_{k,h}]
=
\Ex_p[G_h]
=
p^\top M^S p\sum_{j=0}^{h-1}\|p\|_2^{2j}.
$$
\end{claim}
\begin{proof}
Observe that sampling a movement uniformly from $U_k$
is equivalent to sampling $r_k$ movements from $S$ without replacement,
where each $x^i$ appears exactly $r_kp_i$ times.
Suppose that after the first $j$ movements have been selected, movement $x^i$ has appeared $b_i$ times. Since initially there were $r_kp_i$ copies of $x^i$, there are now $r_kp_i-b_i$ copies remaining, among a total of $r_k-j$ movements. Since all remaining copies are equally likely to be selected next, the probability that the next movement is $x^i$ equals
$
\frac{r_kp_i-b_i}{r_k-j}.
$
Since $j<h$ and $h$ is fixed, we have
$$
\lim_{k\to\infty}\frac{r_kp_i-b_i}{r_k-j}=p_i.
$$
It follows that, as $k$ tends to infinity, the first $h$
movements of a uniform sample from $U_k$ converge in distribution
to $h$ independent samples from $p$.
Indeed, for any fixed sequence of $h$ movements $x^{i_1},\ldots,x^{i_h}$, the probability of sampling this sequence is the product of the corresponding conditional probabilities. Since each conditional probability converges to $p_{i_j}$ as $k$ tends to infinity, the probability of sampling the entire sequence converges to
$
\prod_{j=1}^h p_{i_j}.
$
This is exactly the probability of obtaining the same sequence from $h$ independent samples from $p$.

Since the two agents sample independently, the same holds for
their joint distribution. Moreover, the two agents continue
to the next movement from $S$ precisely when they have
sampled the same movement in the preceding one.
Since $h$ is fixed and $S$ is finite, we have
$
0\leq H_{k,h}\leq h\max_{1\leq i\leq m}|x^i|,
$
and therefore convergence of the joint distributions also implies
convergence of the corresponding expectations. In other words, 
$$
\lim_{k\to\infty}\Ex_{u_k}[H_{k,h}]
=
\Ex_p[G_h].
$$

Now, by Lemma~\ref{lem:rationalrend}, the expected duration of one epoch of $\mathcal A(S,p)$ is $p^\top M^S p$, and the probability that the epoch fails is $\|p\|_2^2$.
Since the agents independently sample new movements after each unsuccessful epoch, the probability of reaching the $(j+1)$-st epoch is $\|p\|_2^{2j}$.
It follows that
$$
\Ex_p[G_h]
=
p^\top M^S p\sum_{j=0}^{h-1}\|p\|_2^{2j}.
$$
Combining the above, we get
$
\lim_{k\to\infty}\Ex_{u_k}[H_{k,h}]
=
p^\top M^S p\sum_{j=0}^{h-1}\|p\|_2^{2j},
$
as wanted. 
\end{proof}

\begin{claim}
\label{claim:BoundedExpectedAdditionalTime}
We have
$
\lim_{h\to\infty}\limsup_{k\to\infty}
\Ex_{u_k}[H_k-H_{k,h}]=0.
$
\end{claim}

\begin{proof}
Let $K_k$ denote the number of initial movements from $S$ that agree between the two independently sampled movements from $U_k$. We set $K_k=r_k$ if the two sampled movements are identical.

First, since $p$ is reflection-invariant, we have $p_i\leq 1/2$ for every $i=1,\ldots,m$. Suppose that the two agents have sampled the same first $j$ movements from $S$, say $x^{i_1},\ldots,x^{i_j}$, where $j\leq r_k/4$.
Let $b_i$ denote the number of times movement $x^i$ appears among these $j$ movements. As in the proof of Claim~\ref{claim:LimitOfHk,h}, the probability that either agent chooses $x^i$ next is
$$
\frac{r_kp_i-b_i}{r_k-j}
\leq
\frac{r_k/2}{3r_k/4}
=
\frac23.
$$
%Since the two agents sample their movements independently, the probability that their next movements agree equals the sum of the squares of these conditional probabilities. Since their sum is $1$, and each is at most $2/3$, this probability is also at most $2/3$.
Since the two agents sample their movements independently, the probability that their next movements agree is
\begin{align*}
\sum_{i=1}^m
\left(\frac{r_kp_i-b_i}{r_k-j}\right)^2
\leq
\frac23\sum_{i=1}^m
\frac{r_kp_i-b_i}{r_k-j} %\\
=\frac23.
\end{align*}
It follows that for all $j\leq\lfloor r_k/4\rfloor$, we have 
$
\Pr_{u_k}(K_k\geq j)
\leq
\left(\frac23\right)^j
$.
At the same time, $\Pr_{u_k}(K_k\geq j)$ is non-increasing in $j$, and therefore, for all $j\leq r_k$ we have 
$$
\Pr_{u_k}(K_k\geq j)
\leq
\left(\frac23\right)^{\min\{j,\lfloor r_k/4\rfloor\}}.
$$
Now let $\ell_{\max}=\max_{1\leq i\leq m}|x^i|$. We observe that each movement from $S$ lasts at most $\ell_{\max}$ time units. Moreover, the agents execute the $(j+1)$-st movement only if their first $j$ movements agree. 
Therefore, for every fixed $h$ and sufficiently large $k$, we obtain
\begin{align*}
\Ex_{u_k}[H_k-H_{k,h}]
&\leq
\ell_{\max}\sum_{j=h}^{r_k-1}
\Pr_{u_k}(K_k\geq j)\\
&\leq
\ell_{\max}\left(
\sum_{j=h}^{\lfloor r_k/4\rfloor}\left(\frac23\right)^j
+
\sum_{j=\lfloor r_k/4\rfloor+1}^{r_k-1}
\left(\frac23\right)^{\lfloor r_k/4\rfloor}
\right)\\
&\leq
\ell_{\max}\left(
\sum_{j=h}^{\infty}\left(\frac23\right)^j
+
r_k\left(\frac23\right)^{\lfloor r_k/4\rfloor}
\right)\\
&=
\ell_{\max}\left(
\frac{(2/3)^h}{1-2/3}
+
r_k\left(\frac23\right)^{\lfloor r_k/4\rfloor}
\right)\\
&=
3\ell_{\max}\left(\frac23\right)^h
+
r_k\ell_{\max}\left(\frac23\right)^{\lfloor r_k/4\rfloor}.
\end{align*}
Since $r_k\to\infty$ as $k\to\infty$, the last term tends to $0$. Consequently,
$$
\limsup_{k\to\infty}
\Ex_{u_k}[H_k-H_{k,h}]
\leq
3\ell_{\max}\left(\frac23\right)^h.
$$
The right-hand side tends to $0$ as $h\to\infty$, proving the claim.
\end{proof}

Combining now Claim~\ref{claim:LimitOfHk,h} with Claim~\ref{claim:BoundedExpectedAdditionalTime}, we obtain
$$
\lim_{k\to\infty}\Ex_{u_k}[H_k]
=
\lim_{h\to\infty}\Ex_p[G_h]
=
p^\top M^S p
\sum_{j=0}^{\infty}\|p\|_2^{2j}
=
\frac{p^\top M^S p}{1-\|p\|_2^2},
$$
proving~\eqref{equa:targetlimit}, as wanted.

\section{Discussion}

We revisited the symmetric rendezvous problem on the line and improved both the upper and lower bounds on its optimal expected rendezvous time $\mathcal R$, compared to what, to the best of our knowledge, were the previously best published bounds
$
\lbOLD\leq\mathcal R\leq\ubOLD
$.
For the upper bound, we introduced hitting families, which impose a stronger restriction than the distance-preserving condition used in previous work. 
This restriction allowed us to search more systematically for good collections of movements and to improve the previously best published upper bound to $\mathcal R<\ub$. 
For the lower bound, we introduced a new hierarchy of relaxations, parameterized by two integers $T$ and $k$, which allow the agents to execute additional moves before their locations are revealed. 
Using this hierarchy, together with the reflection invariance of feasible distributions and a necessary condition for optimality, we established the stronger lower bound $\mathcal R>\lbnew$.
By scaling, this also implies a lower bound of $\lbnew d$ on the worst-case expected rendezvous time over the initial orientations for the unknown-distance problem with initial separation $2d$.
Finally, our structural theorem establishes the first part of
the conjecture of Han et al.~\cite{HanDuVeraZuluaga2008}
in a stronger form. We show that the optimal rendezvous value can be
approached arbitrarily closely using hitting families of
distinct movements of equal length, sampled uniformly.
Thus, although our upper-bound construction required optimizing both the movements and their probabilities, our structural result shows that optimizing the probabilities is unnecessary for approaching the optimal value. In particular, the same construction gives uniform hitting algorithms with expected rendezvous times arbitrarily close to our improved upper bound.

Our results suggest several directions for further work. 
For upper bounds, the hitting property gives a useful way to construct and modify families of movements, and our structural theorem shows that searching within this class is sufficient for approaching the optimal value. It would be interesting to develop more systematic constructions of hitting families, instead of relying primarily on numerical searches. In particular, the uniform-distribution theorem suggests studying purely combinatorial constructions: the probabilities needed for a good strategy may be represented by the choice and arrangement of the movements themselves, without assigning different probabilities to them. For lower bounds, the $(T,k)$-revelation problems provide a hierarchy of finite optimization problems. Investigating other values of $T$ and $k$, together with stronger methods for certifying the resulting bounds, may lead to further improvements.
The main open problem remains to determine whether $\mathcal R$ admits a closed-form expression.

\section*{AI Disclosure}
The author used ChatGPT as an auxiliary tool for exploratory discussions, and for developing, executing and debugging code used to construct and search for hitting families and to perform computational experiments. ChatGPT was also used to investigate methods for verifying positive semidefiniteness using exact arithmetic, to check bibliographic references, to prepare and organize the GitHub repository containing the computational certificates, and to conduct a scientific and editorial audit of the manuscript, including suggestions for linguistic improvements to enhance clarity and readability.
All mathematical claims, proofs, computational results, and their verification remain the full responsibility of the author.

\bibliographystyle{plain}
\bibliography{tighteningrendezvousbib}

\appendix

\section{Material Omitted from Section~\ref{sec:Upper-Bounds Machinery}}
\label{app:upper}

\subsection{Proof of Lemma~\ref{lem:rationalrend}}
\label{app:rationalrend}
\begin{proof}
Since the agents sample $x^i$ and $x^j$ with probability $p_ip_j$, the expected duration of the first epoch is
$$
\sum_{i=1}^k\sum_{j=1}^k p_iM^S_{ij}p_j
=
p^\top M^S p.
$$
By the definition of a hitting family, another epoch is required precisely when the two agents sample the same movement. If they both sample $x^i$, then after $\|x^i\|_1$ time units they remain at distance $2$ and independently restart the same algorithm. 
Since every epoch lasts at most $\max_{x\in S}\|x\|_1$ time units, and the probability of resampling after an epoch is $\|p\|_2^2<1$, it follows that the expected rendezvous time is finite.
Then, we have
$$
R_{\mathcal A(S,p)}
=
p^\top M^S p
+
\|p\|_2^2 ~ R_{\mathcal A(S,p)},
$$
and solving for $R_{\mathcal A(S,p)}$ gives the promised formula. 
\end{proof}

%------------------------------------------------------------------------------------------
\subsection{Extending Movements to a Hitting Family}
\label{app:CommonHittingExtension}
%------------------------------------------------------------------------------------------

\begin{lemma}
\label{lem:CommonHittingExtension}
For every $d\in\naturals$ and every family $S\subseteq\mathcal X_d$ closed under antipodes, there exists a hitting family $\widehat S\subseteq\mathcal X_{2d+3}$ of cardinality $|S|$ such that every movement in $S$ is a prefix of exactly one movement in $\widehat S$.
\end{lemma}

\begin{proof}
Clearly, it suffices to prove the claim for $S=\mathcal X_d$, provided that the extensions of antipodal movements are also antipodal.

For every $x\in\mathcal X_d$, let $b_t(x)$ denote the number of entries among the first $t$ entries of $x$ that are equal to $+1$, and let $b(x)=b_d(x)$.
For two distinct movements $x,y\in\mathcal X_d$, we write $x\prec y$ if $b_t(x)\leq b_t(y)$ for every $t=1,\ldots,d$.
Since $D^x(t)=2b_t(x)-t$, we have that $T(x,y)=+\infty$ if and only if $x\prec y$.
Hence, our objective is to extend the movements in $\mathcal X_d$ so as to guarantee rendezvous for all such ordered pairs.

We partition the nonconstant movements in $\mathcal X_d$ into two families $L$ and $-L$, where
$$
L=\left\{x\in\mathcal X_d:0<b(x)<d/2\right\}
\cup\left\{x\in\mathcal X_d:b(x)=d/2,~x_1=-1\right\}.
$$

For every $x\in L$, we first construct an auxiliary movement $u(x)\in\mathcal X_{d+3}$.
Let $b=b(x)$. The first $b-1$ entries of $u(x)$ are equal to $-1$, the next entry is equal to $+1$, and the remaining $d+3-b$ entries form a movement $v(x)$ having exactly $b$ entries equal to $+1$.

To determine $v(x)$, we enumerate all movements in $\mathcal X_{d+3-b}$ having exactly $b$ entries equal to $+1$ in lexicographic order with $+1$ preceding $-1$, starting with index $0$, and select the movement with index
$$
r(x)=\sum_{t=1}^d b_t(x)-\frac{b(b+1)}{2}.
$$
Observe that the sum above is minimized when the last $b$ entries of $x$ are equal to $+1$, and maximized when the first $b$ entries are equal to $+1$.
Hence, $0\leq r(x)\leq b(d-b)$.
Moreover, letting $n=d-b\geq b$, we have
$$
\binom{n+3}{b}\geq bn+1.
$$
Indeed, the inequality is immediate for $b=1,2$, while for $b\geq3$ we have
$$
\binom{n+3}{b}\geq\binom{n+3}{3}\geq n^2+1\geq bn+1.
$$
Consequently, $v(x)$ is well-defined.

We are now ready to describe the extensions of the movements in $\mathcal X_d$.
For every $x\in L$, we extend $x$ to
$$
\widehat x=(x_1,\ldots,x_d,-u_{d+3}(x),\ldots,-u_1(x)),
$$
and extend $-x$ to $-\widehat x$.
Finally, we extend each of the two constant movements in $\mathcal X_d$ by appending $d+3$ moves in the opposite direction.
Let $\widehat S$ denote the resulting family of movements, which by construction is closed under antipodes.

It remains to show that $\widehat S$ is a hitting family.
To that end, consider any two movements $x,y\in\mathcal X_d$ with $x\prec y$, and let $h=2d+3$.
Observe that for every $x\in L$,
$$
D^{\widehat x}(h)=D^x(d)-D^{u(x)}(d+3)
=2b(x)-d-\left(2(b(x)+1)-(d+3)\right)=1.
$$
Hence, the final displacements of the extensions of the all-$-1$ movement, the movements in $L$, the movements in $-L$, and the all-$+1$ movement are $3$, $1$, $-1$, and $-3$, respectively.

Since $x\prec y$, we have $b(x)\leq b(y)$ and $x_1\leq y_1$.
Consequently, if $x$ and $y$ belong to different families in the above partition, then $D^{\widehat x}(h)-D^{\widehat y}(h)\geq2$, implying that $T(\widehat x,\widehat y)\leq h$.

Next suppose that $x,y\in L$.
We claim that there exists some $t\leq d+3$ such that
$$
D^{u(x)}(t)-D^{u(y)}(t)=2.
$$
Indeed, if $b(x)<b(y)$, then the first $+1$ entry of $u(x)$ precedes that of $u(y)$, and the claim follows by taking $t=b(x)$.
Otherwise, $b(x)=b(y)$ and, since $x\prec y$ and $x\neq y$, we have $r(x)<r(y)$.
By our choice of $v(x)$ and $v(y)$, the first entry in which $u(x)$ and $u(y)$ differ is equal to $+1$ in $u(x)$ and $-1$ in $u(y)$, proving the claim.

Now, since $D^{\widehat x}(h)=D^{\widehat y}(h)$, by the definition of the extensions we have
$$
D^{\widehat x}(h-t)-D^{\widehat y}(h-t)
=D^{u(x)}(t)-D^{u(y)}(t)=2.
$$
Hence, $T(\widehat x,\widehat y)\leq h-t$.
Finally, the case $x,y\in-L$ follows by symmetry, since $-y\prec-x$ and
$T(\widehat x,\widehat y)=T(-\widehat y,-\widehat x)$.

We conclude that $\widehat S$ is a hitting family, as desired.
\end{proof}

%------------------------------------------------------------------------------------------
\subsection{Convergence of the Auxiliary Quadratic Optimization Problem}
\label{app:QuadraticConvergence}
%------------------------------------------------------------------------------------------

\begin{lemma}
\label{lem:QuadraticConvergence}
Let $\alpha_d$ denote the optimal value of~\eqref{equa:auxiliaryquadratic}. Then
$
\lim_{d\to\infty}\alpha_d=\mathcal R.
$
\end{lemma}

\begin{proof}
Consider a feasible solution $p$ to~\eqref{equa:auxiliaryquadratic}, and let $q$ denote the probability that two independent samples from $p$ do not result in a rendezvous within $d$ steps.
By the definition of $M_d$, the expected rendezvous time of the distance-preserving strategy of Braun and Wierman~\cite{BraunWierman2019Bayesian}, obtained by reversing the sampled movements after $d$ unsuccessful steps and then resampling, equals
$$
\frac{p^\top M_dp-3q}{1-q}.
$$
Hence,
$$
p^\top M_dp\geq\mathcal R-(\mathcal R-3)q.
$$
Moreover, since $q\leq(p^\top M_dp)/(2d+3)$ and $\mathcal R\geq3$, we obtain
$$
p^\top M_dp\geq\frac{2d+3}{2d+\mathcal R}\mathcal R.
$$
Since the above inequality holds for every feasible solution $p$, we conclude that $\liminf_{d\to\infty}\alpha_d\geq\mathcal R$.

For the reverse inequality, consider any feasible distribution $\mathcal D$ with finite expected rendezvous time $R_{\mathcal D}$, and let $\tau$ denote the rendezvous time of two independent samples from $\mathcal D$.
Let $p$ be the probability distribution induced by $\mathcal D$ on the movements in $\mathcal X_d$.
Then $p$ is a feasible solution to~\eqref{equa:auxiliaryquadratic}, and
$$
\alpha_d\leq p^\top M_dp
=\Ex_{\mathcal D}[\min\{\tau,d\}]+(d+3)\Pr_{\mathcal D}(\tau>d).
$$
Since $R_{\mathcal D}$ is finite, $(d+3)\Pr_{\mathcal D}(\tau>d)\to0$ as $d\to\infty$, and therefore $\limsup_{d\to\infty}\alpha_d\leq R_{\mathcal D}$.
The result follows since $\mathcal D$ can be chosen so that $R_{\mathcal D}$ is arbitrarily close to $\mathcal R$.
\end{proof}

%------------------------------------------------------------------------------------------
\subsection{Choosing the Movements and Their Probabilities}
\label{app:SelectMovements}
%------------------------------------------------------------------------------------------

Here we describe in more detail the computations involved in Algorithm~\ref{alg:SelectMovements}.
For two movements $u,v$ of length at least $t$, we set
$$
L_t(u,v)=
\begin{cases}
T(u,v), & T(u,v)\leq t,\\
t+1+(D^v(t)-D^u(t))/2, & \mbox{otherwise}.
\end{cases}
$$
Observe that $L_t(u,v)$ is the earliest possible rendezvous time over all extensions of the first $t$ entries of the two movements.
The estimate introduced in Section~\ref{sec:ChoosingMovements} is then given by
$$
C_p(x)=
\frac{\displaystyle\frac12\sum_{u\in\{x,-x\}}\sum_{y\neq u}p(y)L_d(u,y)+dp(x)}
{1-p(x)}.
$$
The denominator accounts for the fact that the two sampled movements are identical with probability $p(x)$.
Notice that the extensions giving rise to the values $L_d(u,y)$ need not be simultaneously attainable for all pairs of movements.

To identify additional movements without enumerating $\mathcal X_d$, consider a prefix $a\in\mathcal X_t$ for some $t<d$.
For every extension $x\in\mathcal X_d\setminus S$ of $a$, we have
$$
C_p(x)\geq\frac12\sum_{y\in S}p(y)\big(L_t(a,y)+L_t(-a,y)\big).
$$
Hence, if the right-hand side exceeds $\sum_{y\in S}p(y)C_p(y)-\epsilon$, we need not examine any extension of $a$.

We next describe how we modify the probability distribution over $S$.
Since we are interested in reflection-invariant distributions, it suffices to consider the family $S_+=\{x\in S:x_1=+1\}$ and the probabilities $w_x=2p(x)$ for every $x\in S_+$.

We use the estimates $C_p(x)$ to modify $w$ by solving a sequence of convex quadratic optimization problems over $\Delta_{|S_+|}$.
In doing so, we favor movements with smaller estimates, while penalizing changes in the probabilities associated with their prefixes.
Whenever additional movements are included in $S$, their initial probabilities are set to zero.
Over the resulting family, we then apply a descent method with respect to the quadratic objective in~\eqref{equa:auxiliaryquadratic}.
Finally, we approximate $w$ by a rational probability vector, from which we obtain $p_d$.

\section{Material Omitted from Section~\ref{sec:Lower-Bounds Machinery}}
\label{app:lower}

\subsection{Proof of Lemma~\ref{lem:revelationvalue}}
\label{app:revelationvalue}

\begin{proof}
First we argue that the Non-Linear Program is well defined. 
We use the convention that the above quotient is equal to $+\infty$ whenever
$p^\top E_{T,k}p=1$. Moreover the latter equality holds if and only if the support of $p$ corresponds to vectors $x^i \in \mathcal X_{T+k}$ with the same prefix on the first $T$ entries. 
Otherwise $1-p^\top E_{T,k}p>0$ (e.g. when $p$ is the uniform distribution). Moreover, we have $p^\top Q_{T,k}p\geq T p^\top E_{T,k}p$, and hence the objective tends to $+\infty$ as $p^\top E_{T,k}p\to1$. Since the probability simplex is compact, the minimum exists.

Next, fix now a probability vector $p$. Since the ordered pair $(x^i,x^j)$ is sampled with probability $p_ip_j$, the expected duration of the first epoch is
$$
\sum_{i=1}^n\sum_{j=1}^n p_ip_jc_{ij}
=
p^\top Q_{T,k}p.
$$
Moreover, the probability that the first epoch ends with resampling is $p^\top E_{T,k}p$. 
If $p^\top E_{T,k}p=1$, the agents never meet, and hence $F_{T,k}(p)=+\infty$.
Otherwise, the expected number of epochs until rendezvous is $1/(1-p^\top E_{T,k}p)$, and since the duration of each epoch is bounded, we have $F_{T,k}(p)<+\infty$.
Since after resampling the agents remain at distance $2$ and start another epoch with the same distribution $p$, we have
$$
F_{T,k}(p)
=
p^\top Q_{T,k}p
+
p^\top E_{T,k}p\,F_{T,k}(p).
$$
Solving for $F_{T,k}(p)$ gives the objective function of the Non-Linear Program.
\end{proof}

\subsection{Proof of Lemma~\ref{lem:revelationcertificate}}
\label{app:sdpcertificate}
\begin{proof}
Consider first a feasible $p\in\Delta_n$ for which the objective of
$\nlp{T}{k}$ is finite, that is 
$1- p^\top E_{T,k}p >0$. 
Since $p\in\Delta_n$, we have $\mathbf1^\top p=1$, and therefore
$$
1-p^\top E_{T,k}p
=(\mathbf1^\top p)^2-p^\top E_{T,k}p
=p^\top\mathbf1\mathbf1^\top p-p^\top E_{T,k}p
=p^\top(\mathbf1\mathbf1^\top-E_{T,k})p
= p^\top B_{T,k} p.
$$

Next we show that the following Semidefinite Program is a relaxation to~\eqref{nlp:Tk}.
\begin{equation*}
\begin{aligned}
\text{minimize}\qquad
& \mathrm{Tr}(Q_{T,k}X)
\\
\text{subject to}\qquad
& \mathrm{Tr}(B_{T,k}X)=1 \\
& X\succeq \bzero,\qquad X\geq\bzero
\end{aligned}
\tag{$\sdp{T}{k}$}
\label{sdp:Tk}
\end{equation*}
Indeed, for the feasible solution $p$ to~\eqref{nlp:Tk}, we find a feasible solution $X$ to~\eqref{sdp:Tk}. For that, we set 
$$
X=\frac{pp^\top}{p^\top B_{T,k}p}, 
$$
and we recall that $p^\top B_{T,k}p>0$. Since $pp^\top$ is a rank-one positive semidefinite matrix, we get that $X\succeq\bzero$. Since also $p\in\Delta_n$, and in particular $p\geq\bzero$, it follows that $X\geq\bzero$ as well. 
Moreover, we have
$$
\mathrm{Tr}(B_{T,k}X)
=\frac{\mathrm{Tr}(B_{T,k}pp^\top)}{p^\top B_{T,k}p}
=1.
$$
Finally, we see that
$$
\mathrm{Tr}(Q_{T,k}X)
=
\frac{\mathrm{Tr}(Q_{T,k}pp^\top)}{p^\top B_{T,k}p}
=
\frac{p^\top Q_{T,k}p}{p^\top B_{T,k}p}.
$$
We conclude that~\eqref{sdp:Tk} is indeed a relaxation of~\eqref{nlp:Tk}. 

Next, we write the dual of this semidefinite program (see~\cite{VandenbergheBoyd1996} for the general syntactic rules). Associate a scalar
$y\in\mathbb R$ with the equality constraint and a symmetric matrix
$N\geq\bzero$ with the entrywise constraint $X\geq\bzero$. The
Lagrangian is
$$
y+\mathrm{Tr}\bigl((Q_{T,k}-yB_{T,k}-N)X\bigr).
$$
Since $X\succeq0$, its infimum over $X$ is finite if and only if
$
Q_{T,k}-yB_{T,k}-N\succeq0.
$
Writing
$
P=Q_{T,k}-yB_{T,k}-N,
$
the dual becomes
$$
\begin{array}{ll}
\text{maximize}
&
y
\\[1mm]
\text{subject to}
&
Q_{T,k}-yB_{T,k}=P+N,
\\
&
P\succeq0,\qquad N\geq\bzero.
\end{array}
$$

Conditions~\eqref{eq:dual-certificate} say precisely that $y=f$,
together with the corresponding matrices $P,N$, is feasible for this
dual. By weak duality~\cite{VandenbergheBoyd1996}, $f$ is at most the
value of the semidefinite relaxation, which in turn is at most the
value of $\nlp{T}{k}$. Hence no feasible solution to $\nlp{T}{k}$ has
value less than $f$.
\end{proof}

\subsection{Verification of the Lower Bound Certificate}
\label{app:integercertificate}

In this section we describe the matrix $Z$ of Section~\ref{sec:NewComputer-AssistedLowerBounds} and verify~\eqref{eq:integercertificate}.
We use the same $T,k,D$ and $f_0$ as in that section.
For convenience, we index the entries of the matrices of Section~\ref{sec:LowerBoundsTheoryHere} by the corresponding pairs of movements.
For $h\geq1$, let
$$
C_h=Q_{h,k}+\frac{17}{4}E_{h,k}.
$$
Recall that $E_{h,k}(x,y)=1$ if and only if $x,y$ agree in their first $h$ moves, in which case $C_h(x,y)=h+17/4$, irrespective of their last $k$ moves.
Since $B_{T,k}=\bone\bone^\top-E_{T,k}$ and $f_0>17/4$, we have
$$
Q_{T,k}-f_0B_{T,k}=C_T-f_0\bone\bone^\top+(f_0-17/4)E_{T,k}.
$$
Hence, it suffices to associate with every movement $x\in\mathcal X_{T+k}$ a vector $y_x$ such that $Dy_x$ is integral and
\begin{equation}
\label{eq:certpair}
y_x^\top y_{x'}\leq C_T(x,x')-f_0
\end{equation}
for all $x,x'\in\mathcal X_{T+k}$.
The row of $Z$ indexed by $x$ is then $Dy_x^\top$.

\paragraph{The rows of $Z$.}
Let $\mathcal P$ be the family of $\lbprefixes$ prefixes of Section~\ref{sec:NewComputer-AssistedLowerBounds}.
Every movement $x\in\mathcal X_{T+k}$ can be written uniquely as $au$, where $a\in\mathcal P$ and $u$ is the remaining movement.
For $a\in\mathcal P$, let $d_a=|a|$ and $h_a=T-d_a$.
For any two prefixes $a,b$ of the same family, denote by $H(a,b)$ the average rendezvous time over the two initial placements of the agents, assuming that each agent moves towards the other as soon as it completes its own prefix.
This gives the earliest possible rendezvous time for each placement, averaged over the two placements.
Let $r=4.233119$, and set $H_{ab}=H(a,b)$ for $a\neq b$ and $H_{aa}=d_a+r$.

We specify $y_{au}$ by a vector $R_a$ followed by one vector for each $c\in\mathcal P$.
The vector corresponding to $c$ is $v_a(u)$ if $c=a$, and $q_{ca}$ otherwise.
In particular, only one of these vectors depends on $u$.
Setting $q_{aa}=\bzero$, let
$$
G_{ab}=R_a^\top R_b+\sum_{c\in\mathcal P}q_{ca}^\top q_{cb}.
$$
For rational numbers $L_{ab}$, with $L_{aa}=0$, we verify the following inequalities
\begin{align}
G_{ab}&\leq H_{ab}+L_{ab}+L_{ba}-f_0,\label{eq:certprefix}\\
v_a(u)^\top v_a(v)&\leq C_{h_a}(u,v)-r,\label{eq:certsame}\\
L_{ab}+v_a(u)^\top q_{ab}+L_{ba}+v_b(v)^\top q_{ba}
&\leq C_T(au,bv)-H_{ab},\label{eq:certdifferent}
\end{align}
where~\eqref{eq:certdifferent} is required only for $a\neq b$.

To see why these suffice, suppose first that $a=b$.
Since the agents are still at distance $2$ after executing $a$, we have
$$
y_{au}^\top y_{av}=G_{aa}+v_a(u)^\top v_a(v)
\leq d_a+C_{h_a}(u,v)-f_0=C_T(au,av)-f_0.
$$
If $a\neq b$, then
$$
y_{au}^\top y_{bv}=G_{ab}+v_a(u)^\top q_{ab}+v_b(v)^\top q_{ba}
\leq C_T(au,bv)-f_0,
$$
as wanted.

\paragraph{Movements with different prefixes.}
Fix $a\neq b$.
In one initial placement the agents meet at the first move at which $a,b$ differ, independently of $u,v$.
For the other placement, let $t_0$ be the rendezvous time used in the definition of $H(a,b)$, and let $t$ be the rendezvous time for $au,bv$, including direct rendezvous after revelation, if needed.
Then
$$
C_T(au,bv)-H_{ab}=\frac{t-t_0}{2}.
$$
For each agent count the moves away from the other agent after completing its own prefix and up to time $t$.
We claim that the sum of the two counts is at most $t-t_0$.

Indeed, compared to the movements defining $t_0$, each such move up to time $t_0$ increases the distance at time $t_0$ by $2$.
Hence, half the distance at time $t_0$ equals the sum of the two counts up to that time.
After time $t_0$, each step decreases half the distance by $1$ minus the number of agents moving away from each other at that step.
It follows that $t-t_0$ equals the sum of the two counts up to time $t_0$ plus the number of moves away from the other agent after time $t_0$ and through time $t$, including any such moves prescribed by the prefixes.
This proves the claim.

Consider the agent executing $a$, and suppose that $d_a<t_0$.
Of its $t-d_a$ subsequent moves, at least $t_0-d_a$ are towards the other agent.
Let $s\in\{-1,+1\}$ be the direction towards the other agent and let $j=\min\{3,t_0-d_a\}$.
For a prefix $w$ of $u$, let $W_j^s(w)$ be the number of moves in direction $-s$ preceding the $j$-th move in direction $s$ in $w$.
If there are fewer than $j$ such moves, we count all moves in direction $-s$ in $w$.
By the choice of $j$, $W_j^s(w)$ is at most the count of this agent up to rendezvous.

The certificate specifies numbers $\lambda_{ab}\in[0,1]$, with $\lambda_{ab}=0$ whenever $d_a\geq t_0$.
When $\lambda_{ab}=0$, we set $L_{ab}=0$ and $q_{ab}=\bzero$.
Otherwise, we use
$$
L_{ab}=\frac{\lambda_{ab}}2\alpha_j,~~q_{ab}=\frac{\lambda_{ab}}2 b_j^s,
$$
where $\alpha_j,b_j^s$ are chosen so that, for the prefix $w$ of $u$ specified below,
\begin{equation}
\label{eq:certprojection}
\alpha_j+v_a(u)^\top b_j^s\leq W_j^s(w).
\end{equation}
Thus, $L_{ab}+v_a(u)^\top q_{ab}$ is at most half the count of the first agent.
Applying the same argument to the second agent proves~\eqref{eq:certdifferent}.

\paragraph{Movements with the same prefix.}
We next specify $v_a(u)$ and verify~\eqref{eq:certsame} and~\eqref{eq:certprojection}.
We describe the construction for $a$ starting with $-1$.
For its antipode we use the same construction, replacing $u$ by $-u$ and $s$ by $-s$.
All the families of prefixes below were checked to have the property that every movement of the required length has exactly one prefix in the family.

Let $w$ be the prefix of $u$ in a prescribed family of $988$ movements of length at most $13$.
Writing $u=wu'$, we specify $v_a(u)$ by a vector $p_w$ followed by a vector depending on $u'$ in coordinates reserved for $w$.
All other coordinates are zero.
In particular, for different prefixes $w,w'$ the inner product reduces to $p_w^\top p_{w'}$.
Let $\rho=4.215029$.
Using exact arithmetic, we verified that
$$
p_w^\top p_{w'}\leq H(w,w')-r~~(w\neq w'),~~
p_w^\top p_w\leq |w|+\rho-r.
$$
The vectors $b_j^s$ are zero outside the coordinates of $p_w$.
For $\alpha=(0.432178,0.875186,1.134856)$, we also verified
$$
\alpha_j+p_w^\top b_j^s\leq W_j^s(w)
$$
for every $w$, both directions $s$ and $j=1,2,3$, proving~\eqref{eq:certprojection}.

Since $h_a>|w|$, distinct prefixes $w,w'$ differ before resampling is possible.
Hence, the first inequality for $p_w^\top p_{w'}$ proves~\eqref{eq:certsame} in this case.
For a common prefix $w$, there remain $h=h_a-|w|\geq9$ moves before resampling is possible.
As before, the agents are again at distance $2$.
It therefore suffices that the vectors associated with the remaining movements $u',v'$ have inner product at most $C_h(u',v')-\rho$.

For this we use four families of prefixes, one for each of $h=9,10,11$ and one for all $h\geq12$.
Let $z$ be the corresponding prefix of $u'$.
We use a vector $p'_z$ followed, when $|z|<h$, by a vector in coordinates reserved for $z$, setting all remaining coordinates to zero.
For all pairs $z,z'$ in each family we verified
$$
(p'_z)^\top p'_{z'}\leq H'_{zz'}-\rho,
$$
where $H'_{zz'}$ is defined as follows.
For $h=9,10,11$, if both prefixes have length at least $h$ and agree in their first $h$ moves, we set $H'_{zz'}=h+17/4$.
In all remaining cases we use $H(z,z')$ for distinct prefixes and $|z|+3.54$ for identical prefixes.
The fourth family contains movements of length at most $12$.
In particular, if $h=|z|=12$ and $z=z'$, the value $|z|+3.54$ is smaller than $h+17/4$.

Hence, if $z\neq z'$ or $|z|\geq h$, we have
$H'_{zz'}\leq C_h(u',v')$,
since either resampling occurs or $H(z,z')$ is a lower bound on the average rendezvous time.
It remains to consider $z=z'$ and $\ell=h-|z|\geq1$.
If $\ell=1$, the next move determines the additional coordinate, equal to $5/4$ or $-5/4$ for moves $-1$ or $+1$, respectively.
For identical moves we use the cost $1+17/4$, and for different moves we use the average of the two earliest rendezvous times.
The minimum difference between the cost and the product of the corresponding coordinates is $57/16>3.54$.

If $\ell\geq2$, there are at least four moves left, since $k=2$.
We associate a vector of dimension $7$ with each of the $16$ possible movements of length $4$.
For different movements we again use the average of the two earliest rendezvous times, and for identical movements we use $6$.
All these costs are at most $6$, whereas resampling contributes $\ell+17/4>6$ to $C_\ell$.
If the four moves are identical and there is no resampling, the agents are still at distance $2$.
They require at least two more moves on average, since rendezvous in one move in one placement requires at least three moves in the other.
Thus, in all cases the cost used is at most the corresponding entry of $C_\ell$.
Over the $16^2$ ordered pairs, the minimum difference between the cost and the inner product of the corresponding vectors is $907/256>3.54$.
This completes the verification of~\eqref{eq:certsame}.

\paragraph{Pairs of prefixes.}
The certificate gives $9{,}110$ prefixes starting with $-1$ which, together with their antipodes, form $\mathcal P$.
For the $i$-th such prefix $a$ we use
$$
R_a=2^{-27}(U_i,V_i),~~R_{-a}=2^{-27}(U_i,-V_i),
$$
where $U_i,V_i$ are the corresponding rows of two integer matrices.
The nonzero $\lambda_{ab}$ are specified for ordered pairs of prefixes starting with $-1$ and their antipodes, with $\lambda_{-a,-b}=\lambda_{ab}$.
All remaining $\lambda_{ab}$ are zero.
We verified the direction $s$ and the value of $t_0-d_a$ for each specified pair.

By symmetry and simultaneous reflection, for each $i\leq j$ it suffices to consider the $i$-th and $j$-th prefixes and then replace the latter by its antipode.
This gives $9{,}110\cdot9{,}111=83{,}001{,}210$ comparisons.
For $a=b$ and for distinct prefixes with the same first move, the respective minima of
$$
H_{ab}+L_{ab}+L_{ba}-G_{ab}
$$
are at least $4.250174221700875$ and $4.250174225901542$.
For prefixes with different first moves, the minimum is exactly $\lbfrac$.
This proves~\eqref{eq:certprefix}.

Finally, the coordinates of $p_w,p'_z$ are integer multiples of $2^{-26}$ and those of the vectors of dimension $7$ are integer multiples of $1/16$.
The numbers $\lambda_{ab}$ and the coordinates of $b_j^s$ are integer multiples of $10^{-6}$.
Since $D$ is divisible by both $2^{27}$ and $2\cdot10^{12}$, $Dy_x$ is integral for every $x$.
This completes the verification of~\eqref{eq:integercertificate}.

%\section{Material Omitted from Section~\ref{sec:UniformDistributionsSuffice}}
%\label{app:uniform}

\subsection{Verification of the Stronger Revelation Lower Bound}
\label{app:recursivecertificate}

In this section we construct the matrices $W_{10}$ and $Z_{10}$ and establish~\eqref{eq:reducedrevelation} and~\eqref{eq:reducedcertificate}.
Our construction uses comparisons between conditional distributions over continuations of movements having the same prefix, as in the work of Han et al.~\cite{HanDuVeraZuluaga2008} and Alpern et al.~\cite{AlpernDuHanLeone2026Rendezvous}.

Throughout this section we fix $T=\lbTnew$ and $k=\lbKnew$, and, as in the previous section, for $h\geq1$ we let
$$
C_h=Q_{h,k}+\frac{17}{4}E_{h,k}.
$$
For a distribution $p$ over movements, we denote by $p_\ell$ the distribution induced by their prefixes of length $\ell$, whenever these prefixes are defined.
For movements $x,y$ of equal length, we use $H(x,y)$ as defined in Appendix~\ref{app:integercertificate}, that is, the average of the two earliest possible rendezvous times given the movements $x,y$.

\paragraph{Reducing the dimension of the matrices.}
For a symmetric matrix $A$ indexed by movements in $\mathcal X_\ell$, we define a symmetric matrix $L_{\ell+1}(A)$ indexed by movements in $\mathcal X_{\ell+1}$ as follows.
For $x,y\in\mathcal X_{\ell+1}$, let $\hat x,\hat y$ denote the movements obtained by deleting their first moves, and set
$$
L_{\ell+1}(A)(x,y)=
\begin{cases}
1+A(\hat x,\hat y),&x_1=y_1,\\
H(x,y),&x_1\neq y_1.
\end{cases}
$$

Suppose that for some $1\leq\ell\leq h+k$ we have
\begin{equation}
\label{eq:recursivepremise}
p^\top C_h p\geq p_\ell^\top A p_\ell
\end{equation}
for every distribution $p$ over $\mathcal X_{h+k}$.
We claim that
\begin{equation}
\label{eq:recursivelift}
p^\top C_{h+1}p
\geq p_{\ell+1}^\top L_{\ell+1}(A)p_{\ell+1}
\end{equation}
for every distribution $p$ over $\mathcal X_{h+k+1}$.
Indeed, if the first moves of the two agents are identical, then the agents are again at distance $2$.
Conditional on their common first move, their remaining movements are independent samples from the same conditional distribution.
Applying~\eqref{eq:recursivepremise} to this distribution and accounting for the first move gives the first case in the definition of $L_{\ell+1}(A)$.
If their first moves are different, resampling is not possible, and revealing their locations after $\ell+1$ moves can only decrease their rendezvous time.
This gives the second case, proving~\eqref{eq:recursivelift}.

\paragraph{The recursive construction.}
To obtain matrices $W_m$, $m=10,\ldots,15$, we first construct $76$ symmetric matrices $A_0,\ldots,A_{75}$, each indexed by the movements in $\mathcal X_9$.
We start with $A_0=C_6$.

The certificate specifies two integer matrices $V^+,V^-$, each with $2^9$ rows and with $327$ and $328$ columns, respectively.
We index movements lexicographically, with $-1$ preceding $+1$, and denote by $J$ the permutation matrix reversing the order of the rows.
We set
$$
V=2^{-32}
\begin{pmatrix}
V^+&V^-\\
JV^+&-JV^-
\end{pmatrix}.
$$
The certificate also specifies $75$ non-negative rational numbers $\lambda_0,\ldots,\lambda_{74}$.

For $x,y\in\mathcal X_9$ and $t=0,\ldots,74$, we define
\begin{equation}
\label{eq:recursiveconstruction}
A_{t+1}(x,y)=
\min_{a,b\in\{-1,+1\}}
2^{-44}\left\lfloor
2^{44}\left(
L_{10}(A_t)(xa,yb)
-\lambda_t(VV^\top)_{xa,yb}
\right)
\right\rfloor,
\end{equation}
where $xa$ denotes the movement obtained by appending move $a$ to movement $x$.
We show by induction on $t$ that
\begin{equation}
\label{eq:recursivecomparison}
p^\top C_{6+t}p\geq p_9^\top A_t p_9
\end{equation}
for every distribution $p$ over $\mathcal X_{9+t}$.

The claim holds for $t=0$ by the definition of $A_0$.
Suppose it holds for some $t\leq74$, and consider a distribution $p$ over $\mathcal X_{10+t}$.
By~\eqref{eq:recursivelift}, we have
$
p^\top C_{7+t}p
\geq p_{10}^\top L_{10}(A_t)p_{10}.
$
Since $\lambda_t VV^\top\succeq\bzero$, we also have
$$
p^\top C_{7+t}p
\geq p_{10}^\top
\left(L_{10}(A_t)-\lambda_t VV^\top\right)p_{10}
\geq p_9^\top A_{t+1}p_9.
$$
The last inequality follows from~\eqref{eq:recursiveconstruction} and the identity
$$
p_9(x)=\sum_{a\in\{-1,+1\}}p_{10}(xa)
$$
for every $x\in\mathcal X_9$.
This completes the induction.

For $m=10,\ldots,15$, starting with matrix $A_{85-m}$, we apply $L_{10},\ldots,L_m$ successively to obtain matrix $W_m$.
By~\eqref{eq:recursivecomparison} and $m-9$ applications of~\eqref{eq:recursivelift}, we obtain
%\begin{equation}
%\label{eq:reducedcomparisongeneral}
$p^\top C_Tp\geq p_m^\top W_m p_m$
%\end{equation}
for every distribution $p$ over $\mathcal X_{T+k}$.
In particular, for $m=10$, this proves~\eqref{eq:reducedrevelation}.

We also note that $W_m$ is invariant under simultaneous reflection of its two indexing movements, that is,
%\begin{equation}
%\label{eq:recursiveinvariance}
$W_m(x,y)=W_m(-x,-y)$.
%\end{equation}
Indeed, this property holds for $C_6$, for $VV^\top$ by the definition of $V$, and is preserved by~\eqref{eq:recursiveconstruction} and by the operators $L_\ell$.

\paragraph{Verification of~\eqref{eq:reducedcertificate}.}
The certificate specifies two integer matrices $Z^+,Z^-$, each with $2^9$ rows and with $511$ and $512$ columns, respectively.
Using the same convention for indexing the movements, we set
$$
Z_{10}=2^{-32}
\begin{pmatrix}
Z^+&Z^-\\
JZ^+&-JZ^-
\end{pmatrix}.
$$
Using exact arithmetic, we constructed $A_0,\ldots,A_{75}$ and $W_{10}$, and verified that the minimum entry of $W_{10}-Z_{10}Z_{10}^\top$ is at least $f_1$, proving~\eqref{eq:reducedcertificate}.

\end{document}